# Robust Adaptive Beamforming for LEO Satellite Constellations under Joint Doppler, Position, and CSI Uncertainty

Ayman Elnashar

*e& UAE (Etisalat), Dubai, UAE, Technology Department, and Adjunct Professor at Khalifa University, Abu Dhabi, UAE.*

*Corresponding Author: ayman.elnashar@ku.ac.ae*

**Abstract—**Low Earth orbit (LEO) satellite constellations impose three beamforming requirements that terrestrial massive multiple-input multiple-output (massive-MIMO) solutions do not jointly address: non-stationary link geometry, compound channel state information (CSI), ephemeris, and Doppler uncertainty, and severe complexity constraints from radiation-hardened space processors. Existing robust beamformers based on semidefinite programming (SDP) and second-order cone programming (SOCP) achieve worst-case optimality at per-snapshot complexity $\mathcal{O}(M^{3.5})$ and $\mathcal{O}(M^3)$ respectively, four to five orders of magnitude above flight-qualified throughput. We propose LEO-AS-RAB, a robust adaptive beamformer for the LEO regime built on a dual-space trust-region active-set formulation, with per-snapshot complexity $\sim\mathcal{O}(M^2)$. It introduces a dynamic adjacent-satellite null mechanism with explicit birth and retirement rules, and a space-grade feasibility analysis. A unified angle–Doppler worst-case constraint is also derived. Its Doppler term vanishes when the array samples every element at the same instant, which is the architecture used here, so the constraint reduces to its angular form; the term is non-zero only when subarrays are sampled at different times. At $\mathrm{M} = 256$, LEO-AS-RAB attains pass-averaged signal-to-interference-plus-noise ratio (SINR) of +20.7 ± 0.3 dB over 50 Monte Carlo passes. That is 6.1 dB above a practical codebook-plus-nulling beamformer, 9.5 dB above a tuned robust Capon beamformer, and 15.4 dB above an ablation of the proposed method that tracks the same geometry but admits only angular constraints, with the adjacent-satellite nulls removed. The per-update cost is 1.36 MFLOP, roughly three orders of magnitude below SOCP and SDP. The algorithm occupies the favorable Pareto-feasible region of the SINR-versus-complexity surface for on-board LEO deployment.

## I. INTRODUCTION

LOW Earth orbit (LEO) satellite constellations have, within the last five years, become the fastest-growing segment of commercial wireless infrastructure, and are now central to integrated satellite-terrestrial architectures for 6G [1]. Operational deployments now exceed ten thousand satellites [2]; planned expansion to direct-to-cell and broadband megaconstellations (Starlink [3], OneWeb, Amazon Kuiper, Chinese Guowang, Telesat Lightspeed) is expected to reach several tens of thousands of satellites by the end of the decade [4]–[5]. Each LEO payload is typically equipped with a large phased array, from hundreds to over a thousand elements. The array must simultaneously steer a dense pattern of spot beams toward ground users while suppressing mutual interference from adjacent satellites of the same and neighboring constellations [6], [7].

Beamforming on LEO payloads differs from terrestrial massive-MIMO deployment in three respects. First, LEO satellites at ~550 km altitude orbit at 7.8 km/s, producing line-of-sight (LoS) angle change up to 0.7° per second for zenith passes relative to a fixed ground user, with a total visibility window of only 6–10 minutes per pass. Doppler shifts reach approximately ±200 kHz at Ka-band (Set 5-2, 600 km altitude) and up to ±1 MHz at V-band (40 GHz) [8], [9]. Adjacent-satellite geometry with respect to a given user evolves on the same second-scale timescale. Second, the dominant uncertainty sources differ: Channel state information (CSI) feedback is bandwidth-limited over the long satellite link. Satellite ephemeris derived from two-line element (TLE) propagation has kilometre-level position error, which at 550 km slant range corresponds to 0.2°–0.5° of angular error; Global Navigation Satellite System (GNSS) determination is considerably more accurate, so the worst-case bound adopted here covers the combined ephemeris, attitude and terminal-position contributions rather than orbit determination alone; and Doppler precompensation by the user equipment, though accurate to within hundreds of Hz, is not exact. Third, on-board signal processing must execute on radiation-hardened space-grade processors (e.g., BAE Systems RAD750, NASA HPSC) with throughput two to three orders of magnitude below terrestrial baseband units, and must meet strict power and thermal budgets [10].

The state of the art in LEO beamforming reflects this gap. Operational LEO constellations currently employ conjugate beamforming [8] or grid-of-beams with on-board regeneration. Both are adequate in practice only because the active user loading per satellite has so far been modest. As constellations saturate under direct-to-cell traffic [9] and densify, adjacent-satellite interference under International Telecommunication Union (ITU) Article 22 equivalent power flux density (EPFD) constraints [11] becomes the dominant impairment and simple conjugate patterns are no longer sufficient. Robust adaptive methods based on semidefinite programming (SDP) [12], [13] or second-order cone programming (SOCP) [14] have been proposed for satellite scenarios, but their per-snapshot complexity is $\mathcal{O}(M^{3.5})$ (SDP, interior-point) and $\mathcal{O}(M^3)$ (SOCP) respectively, and they cannot meet a 10-Hz update cadence on radiation-hardened processors at the array sizes ($M \geq 256$) targeted by next-generation NTN.

A parallel line of work improves robustness by reconstructing the interference-plus-noise covariance rather than by inflating an uncertainty ball. Gu and Leshem [15] reconstruct the covariance by integrating the Capon spectrum over an interference sector and re-estimate the desired steering vector; Huang et al. [16] refine the reconstruction to avoid the sector integration cost. Ruan and de Lamare develop low-complexity alternatives based on shrinkage mismatch estimation [17] and on low-rank and cross-correlation structure [18], and Zhang et al. [19] sample the spatial power spectrum directly. Liao et al. [20] address main-beam control explicitly, which is the concern our multi-constraint gain-preservation set addresses through grid neighbors. More recently, Irani et al. [21] replace the worst-case formulation with a distributionally robust one that maximizes SINR over a moment-constrained ambiguity set. These methods target the same mismatch problem from a different direction and are largely complementary to the present work: they reshape the covariance estimate, whereas LEO-AS-RAB constrains the response and leaves the recursive covariance untouched. Their per-snapshot cost is dominated by an eigendecomposition or a sector integration, which places them in the same complexity class as the diagonally-loaded and eigenspace baselines evaluated in Section VII rather than in the flight-feasible region targeted here.

A third line of work addresses beamforming for LEO constellations directly. You et al. [22] establish massive-MIMO transmission for LEO satellites with full frequency reuse, using statistical CSI to avoid the instantaneous-CSI acquisition problem that the long round trip makes acute. Liu et al. [23] treat the angle-of-departure estimation error and satellite attitude jitter as random perturbations and integrate over them to obtain a downlink precoder robust to angular mismatch under per-antenna power constraints, which is the closest prior treatment of the pointing uncertainty considered here. Alsenwi et al. [24] pose the problem as risk-aware learning, optimizing hybrid precoding for energy efficiency under a quality-of-service constraint. Guidotti et al. [25] survey the physical- and MAC-layer consequences of the satellite channel for 3GPP non-terrestrial networks, including the Doppler and delay impairments modelled in Section II. Recent work broadens the design space in directions complementary to the present one. Lin et al. [26] apply rate-splitting multiple access to integrated satellite and aerial networks, trading interference management against terminal decoding complexity. Lin et al. [27] jointly optimize the satellite and base-station beamforming with the phase shifts of a refracting reconfigurable intelligent surface, minimizing total transmit power in a hybrid satellite-terrestrial relay. A movable-antenna formulation couples array geometry to a cross-domain optimization framework for LEO payloads [28], and the technical routes and open problems of direct-to-smartphone operation in 6G non-terrestrial networks are reviewed in [29]. These are downlink transmit designs, multiple-access schemes, learning formulations or overviews; the present paper addresses the uplink receive problem with an explicit worst-case constraint set and a per-snapshot complexity compatible with on-board execution.

We propose LEO-AS-RAB, a robust adaptive beamformer for the LEO regime. It is built on the dual-space trust-region active-set formulation of [30]–[32]. The underlying active-set algorithm has per-snapshot complexity $\mathcal{O}(M^2 + |\mathcal{A}|^2 M)$ where $|\mathcal{A}|$ is the size of the active constraint set (typically $|\mathcal{A}| \leq 5$). Its dual-space projection is invariant to covariance scaling, which makes it compatible with the unnormalized covariance recursion used in real-time adaptation. The formulation is set out in [32], which extends [30] and [31]. That cost makes the approach attractive for space-grade deployment, but the formulation as given addresses neither the non-stationary link geometry nor the compound uncertainty of LEO operation. The present paper contributes three design elements that do.

*The contributions of this paper are as follows:*

*C1) Angle–Doppler unified worst-case constraint:* The angular-only worst-case inequality of classical multi-beam robust LCMV is generalized to an angle–Doppler inequality. The extended steering vector incorporates both direction-of-arrival and residual Doppler offset, and the uncertainty set becomes the product of a two-dimensional angular disk and a scalar Doppler interval. The coupling is shown to collapse, under the standard linearization of worst-case robust LCMV, to an augmented bound on the angular constraint with no increase in constraint count. The augmentation vanishes for the simultaneously sampled planar array used throughout this paper, so C1 is a scoped structural result rather than a source of measured gain.

*C2) Adjacent-satellite interference as dynamic null constraints:* In LEO constellations with thousands of satellites, the subset visible to a given user changes on second-scale. Each adjacent satellite within a configurable interference cone is admitted as a dynamic null constraint (upper-bounded inner product) and is retired when it exits the horizon. The active-set machinery handles constraint birth and death without re-warming, a mechanism that proves essential for LEO-AS-RAB's robustness to multi-plane interference.

*C3) Space-grade feasibility analysis:* The per-snapshot operation count, working-set memory footprint, and numerical precision requirements are characterized analytically and compared against the datasheet throughput of representative space-grade processors (RAD750, HPSC, Xilinx RT Kintex UltraScale). For $M = 256$ at a 10 Hz update rate, that comparison is derated using measured single-precision kernel timings and a stated allowance for memory protection, thermal margin and task switching. The usable margins are more than two orders of magnitude below what datasheet peak suggests, which leaves the fabric-class parts with large margin and the scalar flight processors without.

The remainder of this paper is organized as follows. Section II establishes the LEO constellation and link model, including

Keplerian geometry, Doppler, and the compound uncertainty model, and summarizes the 3GPP NTN scenarios used for simulation. Section IV develops the LEO-specific robust beamforming formulation, including the angle–Doppler constraint (C1) and the dynamic adjacent-satellite null mechanism (C2). Section V presents Algorithm 1 (LEO-AS-RAB) with per-snapshot complexity analysis. Section VI develops the space-grade feasibility analysis (C3). Section VII presents simulation results for Scenario A, a single pass with a stationary ground user. Section VIII concludes. Appendix A states and proves Lemma 1; Appendix B states and proves Lemma 2.

*Notation.* Lowercase bold letters denote vectors; uppercase bold letters denote matrices. The transpose, complex conjugate, and Hermitian transpose of $\boldsymbol{A}$ are denoted by $\boldsymbol{A}^T$, $\boldsymbol{A}^*$, and $\boldsymbol{A}^{\mathrm{H}}$, respectively. The Euclidean norm of a vector $\boldsymbol{x}$ is $\|\boldsymbol{x}\|$. $\mathrm{Re}\{\cdot\}$ and $\mathrm{Im}\{\cdot\}$ denote real and imaginary parts. The $M \times M$ identity is denoted $\boldsymbol{I}_M$. The Kronecker product is $\otimes$, the Hadamard product is $\odot$, and the expectation operator is $\mathrm{E}[\cdot]$. Calligraphic letters denote sets; $|\cdot|$ denotes cardinality of a set or absolute value of a scalar as context indicates.

## II. LEO System Model

### *A. Constellation Geometry and Keplerian Dynamics*

Consider a LEO constellation of $S$ satellites in near-circular orbits. The instantaneous position of satellite $\boldsymbol{s}$ in an Earth-Centered Earth-Fixed (ECEF) frame is $\boldsymbol{p}_s(t) \in \mathbb{R}^3$ with velocity $\boldsymbol{v}_s(t) \in \mathbb{R}^3$; the served ground user is at a fixed location $\boldsymbol{p}_{\mathrm{u}} \in \mathbb{R}^3$.

$$\boldsymbol{r}_s(t) = \boldsymbol{p}_s(t) - \boldsymbol{p}_{\mathrm{u}}, \;\; d_s(t) = \|\boldsymbol{r}_s(t)\| \tag{1}$$

The line-of-sight unit vector from the user to the satellite is $\boldsymbol{u}_s(t) = \frac{\boldsymbol{p}_s(t) - \boldsymbol{p}_{\mathrm{u}}}{\|\boldsymbol{p}_s(t) - \boldsymbol{p}_{\mathrm{u}}\|}$, and the azimuth $\theta_s(t)$ and elevation $\varphi_s(t)$ relative to the local east-north-up (ENU) frame at the user are obtained by standard spherical-coordinate conversion. The satellite’s velocity magnitude $\|v_s\| \approx 7.6 \text{ km/s}$ (at altitude $\approx 600 \text{ km}$) produces angular rates up to 0.7°/s during the high-elevation portion of a pass.

### *B. Doppler Frequency Model*

For a carrier frequency $f_{\mathrm{c}}$ and speed of light $c$, the first-order relativistic Doppler shift induced at the user by satellite $\boldsymbol{s}$ is

$$f_{\mathrm{D,s}}(t) = \frac{f_{\mathrm{c}}}{c} \boldsymbol{v}_{\mathrm{s,u}}{}^T(t) \boldsymbol{u}_s(t) \tag{2}$$

with $f_{\mathrm{c}} = 20 \text{ GHz}$ (Ka uplink) producing peak Doppler on the order of ±200 kHz during the high-elevation, high-radial-velocity portion of the pass (consistent with the simulated geometry of Section VII). User-terminal pre-compensation reduces this to a residual on the order of 500 Hz, the value adopted as the worst-case bound in Section IV-A.

### *C. Satellite Phased-Array Model*

Each satellite is equipped with a phased array of $M = M_{\mathrm{x}} \times M_{\mathrm{y}}$ half-wavelength-spaced elements forming a uniform planar array (UPA). For azimuth $\theta$ and elevation $\varphi$ measured in the array-body coordinate system, the array steering vector at the element level factorizes as

$$\boldsymbol{a}(\theta, \varphi) = \boldsymbol{a}_{\mathrm{y}}(\varphi) \otimes \boldsymbol{a}_{\mathrm{x}}(\theta, \varphi) \tag{3}$$

with unit-modulus entries so that $|\boldsymbol{a}_m(\theta, \varphi)| = 1$ for all $m$. In what follows, the body-frame angles of the user relative to satellite $\boldsymbol{s}$ are denoted $\theta_0$, obtained from the slant direction and the satellite attitude quaternion. The satellite attitude is nominally Earth-pointing with yaw along the velocity vector; small attitude perturbations contribute to the position uncertainty discussed in Section II-E. Three array configurations are used in this paper: $M = 64\,(8 \times 8)$, $M = 256\,(16 \times 16)$, and $M = 1024\,(32 \times 32)$, representative of current and near-future Ku/Ka-band LEO payloads.

### *D. Received Signal Model*

Consider the uplink return link in which the reference satellite $s_0$ receives the served user $u_0$ on its on-board phased-array receiver in the presence of $K$ adjacent-satellite uplink users from neighboring orbital planes whose transmissions leak into the reference satellite’s beam through co-channel reuse. The received signal at the on-board satellite receive array is $\boldsymbol{x}(k) \in \mathbb{C}^M$, where $M$ is the satellite array size and $k = 1, 2, \ldots$ is the symbol-rate snapshot index. The standard linear array model with desired uplink-data signal, adjacent-satellite uplink interference, and additive thermal noise is used.

$$\boldsymbol{x}(k) = \boldsymbol{a}(\theta_0, \varphi_0, f_{\mathrm{D}}) \boldsymbol{s}_{\mathrm{d}}(k) + \sum_{j=1}^{\mathcal{K}} \boldsymbol{a}\left(\theta_j, \varphi_j, f_{\mathrm{D,j}}\right) \boldsymbol{u}_j(k) + \boldsymbol{v}(k) \tag{4}$$

where $s_{\mathrm{d}}(k)$ is the desired user uplink-data waveform with average power $\sigma^2{}_{\mathrm{d}}$, $u_j(k)$ is the uplink waveform of the user served by adjacent satellite $j$ with received power $\sigma^2{}_j$ (after path-loss and attitude-pattern weighting), and $\boldsymbol{v}(k)$ is additive white complex Gaussian thermal noise with covariance $\sigma^2{}_n \boldsymbol{I}_M$. The signal-to-interference-plus-noise ratio (SINR) at the satellite array output, after applying weight vector $\boldsymbol{w} \in \mathbb{C}^M$, is the standard quadratic form $\mathrm{SINR}(\boldsymbol{w}) = \frac{\sigma^2{}_{\mathrm{d}} \left|\boldsymbol{w}^{\mathrm{H}} \boldsymbol{a}(\theta_0)\right|^2}{\boldsymbol{w}^{\mathrm{H}} \boldsymbol{R}_{\mathrm{IN}} \boldsymbol{w}}$, where $\boldsymbol{R}_{\mathrm{IN}}$ is the interference-plus-noise covariance.

### *E. Compound Uncertainty Model*

Three uncertainty sources are active jointly in LEO beamforming.

1) *CSI uncertainty*: Bandwidth-limited uplink pilot signaling induces a bounded error in the nominal user steering vector. The true user channel is $\boldsymbol{a}_{\mathrm{u}} = \boldsymbol{a}(\theta_0, \varphi_0) + \boldsymbol{e}_{\mathrm{u}}$ with $\|\boldsymbol{e}_{\mathrm{u}}\| \leq \zeta_{\mathrm{u}}$, where $\zeta_{\mathrm{u}}$ parameterizes the CSI uncertainty radius. Representative values: $\zeta_{\mathrm{u}} = 0.1\sqrt{M}$ for 6 dB pilot SNR and $\zeta_{\mathrm{u}} = 0.25\sqrt{M}$ for low-rate coded feedback.

2) *Satellite-position uncertainty*: Two-line-element propagation gives kilometre-level position error; at 550 km slant range a 1 km error corresponds to a LoS-direction angular error with standard deviation $\sigma_{\theta} \approx 0.1°$. On-board GNSS with carrier-phase refinement is considerably more accurate, so the uncertainty set is parameterized by a worst-case angular bound $\zeta_p$ on the 3-sigma radius; representative values: $\zeta_p = 0.3°$ (modern tracking) and $\zeta_p = 0.5°$ (TLE-propagated coarse ephemeris).

3) *Residual Doppler uncertainty*: As introduced in Section II-B, the residual post-precompensation Doppler is bounded by $|\Delta f_{\mathrm{D}}| \leq \bar{\Delta} = 500$ Hz, the worst-case figure for narrowband ground users with GNSS-aided pre-compensation. This uncertainty couples into the spatial-domain through angle–Doppler coupling (Lemma 1, Appendix A) and modifies the effective steering vector seen at the satellite array.

### *F. 3GPP NTN Compliance and Scenarios*

Simulation scenarios are aligned with 3GPP TR 38.821 [33], with radio transmission and reception parameters per 3GPP TS 38.108 [34] "Solutions for NR to support non-terrestrial networks," specifically Set 5-2 (Ka-band LEO at 600 km, dense urban) as the primary evaluation baseline. Table I lists the principal link-budget parameters. A secondary benchmark uses a Starlink-like geometry at 550 km (Shell 1, 53° inclination) as proposed in [4], [35], with 1,584 satellites distributed across 72 orbital planes × 22 satellites. Ephemeris is propagated using the SGP4 model [36] seeded from a public TLE snapshot.

TABLE I
LEO SYSTEM PARAMETERS (3GPP TR 38.821 SET 5-2 AS PRIMARY)

| Parameter | Value |
| --- | --- |
| Carrier frequency (uplink) | 20 GHz (Ka-band) |
| Orbital altitude | 600 km (primary), 550 km (Starlink-like) |
| Satellite array size M | 256 (primary), 64 / 1024 (sensitivity) |
| Array layout | UPA, λ/2 spacing, 16 × 16 |
| UE EIRP (handset uplink) | 23 dBm |
| Satellite G/T | −5.0 dB/K |
| Receiver noise figure | 2.5 dB |
| Per-element SNR at array | 5 dB |
| Per-interferer INR | 15 dB |
| Adjacent-plane interferers | 4 |
| Ephemeris / pointing uncertainty | 0.5° |
| CSI uncertainty | 10 % |
| Residual Doppler after pre-compensation | 500 Hz |
| Slot duration / snapshots per slot | 1.0 ms / 16 |
| Beam-update rate | 10 Hz |
| CSI feedback cadence | 100 ms |
| Ephemeris update cadence | 1 s (broadcast) |

The scenarios in Section VII also include Set 5-1 (geostationary Earth orbit (GEO) Ka-band), Set 6-2 (medium Earth orbit (MEO) Ka-band), and an aeronautical user variant (Mach 0.8, 10 km altitude) consistent with 3GPP TR 38.863 [37].

## III. DUAL-SPACE TRUST-REGION ACTIVE-SET BEAMFORMING

This section sets out the multi-beam worst-case robust LCMV formulation used in the remainder of the paper. The three properties at the end of the section, scaling invariance, active-set economy, and primary-first inclusion, are used in Sections IV and V.

### *A. Multi-Beam Worst-Case LCMV Problem*

Let $\boldsymbol{L} = [\boldsymbol{\ell}_1, \ldots, \boldsymbol{\ell}_N]$ be the $M \times N$ matrix whose columns are candidate steering vectors defining gain-preservation directions in the user vicinity, and let $\boldsymbol{\nu} = [\boldsymbol{\nu}_1, \ldots, \boldsymbol{\nu}_N]$ be the corresponding worst-case bounds. The robust linear constraint minimum variance (LCMV) problem with multiple worst-case constraints (MBWC) takes the form

$$\min_{\boldsymbol{w}} \boldsymbol{w}^{\mathrm{H}} \boldsymbol{R} \boldsymbol{w} \;\; s.t. \;\; \mathrm{Re}\{\boldsymbol{w}^{\mathrm{H}} \boldsymbol{L}\} \geq \boldsymbol{\nu}^{T} \|\boldsymbol{w}\| + \boldsymbol{1}^{T} \tag{5}$$

where $\boldsymbol{R}$ is the sample receive covariance and the inequality is componentwise in $\nu$. Formulation (5) generalizes the single-beam worst-case constraint of [30], [31] to the multi-constraint regime needed for adjacent-satellite null tracking and angle–Doppler robustness in Section IV.

### *B. Dual-Space Active-Set Projection*

Let $\mathcal{A} \subseteq \{1, \ldots, N\}$ be the active set of binding constraints at the current snapshot, and let $\boldsymbol{L}_{\mathcal{A}}$ be the $M \times |\mathcal{A}|$ submatrix of $\boldsymbol{L}$ formed by the columns in $\mathcal{A}$. The dual-space trust-region active-set MBWC algorithm (DTR-AS-MBWC) of [30]–[32] solves (5) by an adaptive Newton step from the current iterate $\boldsymbol{w}(k)$ toward the unconstrained minimum-variance direction. The algorithm is summarized here in self-contained form. The angle–Doppler unified bound and the dynamic null mechanism are developed in Section IV.

$$\boldsymbol{w} = \boldsymbol{w} - \mu \boldsymbol{R} \boldsymbol{w} \tag{6}$$

$$\mu = \mu_0 \frac{\|\boldsymbol{R}\boldsymbol{w}\|^2}{(\boldsymbol{R}\boldsymbol{w})^H \boldsymbol{R} (\boldsymbol{R}\boldsymbol{w})} \tag{7}$$

in which the trust-region scale is fixed at $\mu_0 = 0.1$ throughout; the denominator is a cubic form in R, so the step is invariant to any rescaling of R and is not identically unity. This is followed by a minimum-norm correction $\boldsymbol{\Delta w} = \boldsymbol{L}_{\mathcal{A}} \boldsymbol{\tau}$ that restores feasibility on the active set. The Lagrange multipliers $\boldsymbol{\tau}$ satisfy $\boldsymbol{\tau} \geq 0$ (Karush–Kuhn–Tucker (KKT) complementary slackness; see [32]) and are obtained as the solution of a real-valued $|\mathcal{A}| \times |\mathcal{A}|$ linear system at cost $\mathcal{O}(|\mathcal{A}|^2 M + |\mathcal{A}|^3)$.

$$\mathrm{Re}\{\boldsymbol{L}_{\mathcal{A}}{}^{\mathrm{H}} \boldsymbol{L}_{\mathcal{A}}\} \tau = \boldsymbol{d} \tag{8}$$

with the deficit vector $\boldsymbol{d} \in \mathbb{R}^{|\mathcal{A}|}$ whose ⟨j⟩-th entry is the amount by which constraint ⟨j⟩ must be raised to become tight, given componentwise by $\boldsymbol{d}_j = \nu_j \|\tilde{\boldsymbol{w}}\| + 1 - \mathrm{Re}\{\tilde{\boldsymbol{w}}^{\mathrm{H}} \boldsymbol{\ell}_j\}$, for $j \in \mathcal{A}$. The crucial property, proved in [32, Theorem 1], is that (8) depends only on the active steering submatrix $\boldsymbol{L}_{\mathcal{A}}$ and on the current weight $\tilde{\boldsymbol{w}}$; it does not depend on the absolute scale of $\boldsymbol{R}$. This scaling invariance is what makes the algorithm compatible with the unnormalized covariance recursion used in the real-time adaptive implementation. The updated weight is $\boldsymbol{w} \leftarrow \tilde{\boldsymbol{w}} + \boldsymbol{L}_{\mathcal{A}} \tau$, clipped to non-negative $\boldsymbol{\tau}$.

### *C. Eigenstructure-Based $\boldsymbol{\nu}$ Adaptation*

The empirical tuning of $\nu$ in earlier multi-beam worst-case work [38] was replaced in [32] by a data-driven update using the eigenstructure of the noise-plus-interference covariance. For each constraint group $i$ (primary, grid neighbours, adjacent-satellite nulls) with steering column $\boldsymbol{\ell}_i$, let $\boldsymbol{e}_1$ denote the unit-norm principal eigenvector of the Hermitian part of the current covariance R, and define the normalised projection $\rho_i = \frac{|\boldsymbol{e}_1^{\mathrm{H}} \boldsymbol{\ell}_i|^2}{M}$. The bound is then updated by (9), where $\rho_i$ measures how strongly the dominant interference direction aligns with constraint i.

$$\nu_i(k) = 0.8\nu_i(k-1) + 0.2\nu_i^{(0)} \cdot \text{clip}\left(\frac{1}{\max(\rho_i, 0.05)}, 0.5, 2.0\right) \tag{9}$$

in which $\nu_i^{(0)}$ is the nominal bound of group $i$ fixed at initialisation, $\text{clip}(x, a, b) = \min(\max(x, a), b)$, and the inner floor $0.05$ prevents division by a vanishing projection. The update is applied every 30 snapshots after a 50-snapshot warm-up. A large $\rho_i$ relaxes the bound towards $\frac{\nu_i^{(0)}}{\rho_i}$; a small $\rho_i$ leaves it near nominal. The momentum weights $(0.8, 0.2)$ and the clip window $[0.5, 2.0]$ bound the correction away from collapse and runaway growth. The eigenvector is obtained by power iteration on $\boldsymbol{R}$, warm-started from the previous estimate, at $\mathrm{O}(M^2)$ per application and $\mathrm{O}(M^2/30)$ amortised per snapshot; no full eigendecomposition is required.

### *D. Properties of the LEO-AS-RAB Algorithm*

The algorithm summarized in Section III-A through III-C exhibits three structural properties that are preserved throughout this paper and are central to space-grade deployment.

Property 1 (Scaling invariance). System (8) depends on $\boldsymbol{L}_{\mathcal{A}}$ and on the current weight $\tilde{\boldsymbol{w}}$, not on the absolute scale of $\boldsymbol{R}$. This property is essential for the time-varying LEO setting, where the covariance accumulates over snapshots taken under non-stationary Doppler and angular dynamics.

Property 2 (Active-set economy). When $|\mathcal{A}| \ll N$, the per-snapshot projection cost is $\mathcal{O}(|\mathcal{A}|^2 M)$, negligible against the $\mathcal{O}(M^2)$ covariance update. The LEO extension in Section V shows that $|\mathcal{A}|$ remains small ($\leq 5$) even when the underlying constraint grid is angle–Doppler dense.

Property 3 (Primary-first rule). The nominal look-direction constraint is always included in $\mathcal{A}$ whenever the user is visible. This preserves pointing accuracy at the cost of a single degree of freedom and is retained unchanged in LEO-AS-RAB.

### *E. Relation to* [30]–[32]

The formulation summarized in Section III-A through III-C is that of [30]–[32]. It supplies the dual-space projection and its Gram system, the covariance-scaling invariance property, the per-snapshot complexity order, the warm-start protocol, and the multiplier treatment for lower-bound constraints. The covariance update, adaptive Newton step, active-constraint selection and weight correction of Algorithm 1 follow that formulation directly.

Three results in the present paper are not available in [30]–[32]. First, Lemma 2 and its proof in Appendix B extend the active-set formulation from lower-bound gain constraints to a mixed set containing both lower-bound gain constraints and upper-bound magnitude constraints, which [32] does not admit. The reduction establishes the phase rotation that makes the modulus constraint linear, the negated-column construction under which a single condition $\boldsymbol{\tau} \geq 0$ governs both constraint classes, the class-dependent deficit that omits the distortionless offset for null rows, and the feasibility of the iterate across constraint birth and death. Without it the two constraint families cannot share one Gram system, and the dynamic null mechanism would require a conic solve per snapshot rather than the linear solve of Section V-D. Second, Lemma 1 identifies the sampling-schedule delay spread, rather than the aperture propagation delay or the coherent slot length, as the quantity governing Doppler-induced spatial mismatch, and shows that the Doppler term vanishes identically for a simultaneously sampled array. Third, the birth and retirement rules R1–R5 of Section IV-B and the composite constraint matrix of Section IV-D address a constraint set that varies with geometry, whereas [30]–[32] assume a set fixed for the duration of the estimate.

The empirical separation follows the same line. The angle-only ablation of Section VII-A applies the formulation of [32] with per-snapshot geometry tracking and no null constraints and attains +5.37 ± 0.32 dB against +20.73 ± 0.28 dB for the proposed method, a paired difference of +15.36 dB with a 95% confidence interval of [+15.24, +15.48]. Since the two share the same algorithm, complexity order and tracking mechanism and differ only in the constraint class admitted, that difference is attributable to the mixed-constraint result of Lemma 2.

## IV. LEO ROBUST BEAMFORMING FORMULATION

Section II established the compound uncertainty model for LEO beamforming. This section develops the two formulation-level design elements: an angle–Doppler unified worst-case constraint (C1); and adjacent-satellite interference as dynamic null constraints (C2). Protected-direction constraints derived from ITU Article 22 EPFD masks [11] are shown to enter C2 as ordinary null rows and are treated at the end of the section. Section III summarized the dual-space active-set algorithm of [32] in self-contained form. The specializations introduced below preserve the algorithm’s scaling-invariance and active-set economy properties (Section III-D).

### ***A**. Angle–Doppler Unified Worst-Case Constraint (C1)*

The element-level steering vector used in (4) depends on the arrival angle and on the residual Doppler experienced during the symbol-rate snapshot window. Under flat fading across the narrowband slot, the Doppler-augmented steering of the m-th element is

$$\boldsymbol{a}_m(\theta, \varphi, f_{\mathrm{D}}) = \boldsymbol{a}_m(\theta, \varphi)\, \boldsymbol{e}^{\mathrm{j}2\pi \mathrm{f}_{\mathrm{D}} T_m} \tag{10}$$

where $T_m$ is the per-element time offset relative to the array reference (zero for a planar array sampled simultaneously, non-zero for subarray-sequential or space-time sampling) and $T_{\mathrm{slot}}$ is the coherent accumulation time over which the snapshot is integrated.

Let $\boldsymbol{a}(\theta, \varphi, f_{\mathrm{D}})$ denote the $M \times 1$ joint steering vector. The angle–Doppler worst-case set attached to the nominal user direction $(\theta_0, \varphi_0)$ is

$$\mathcal{U} = \left\{\boldsymbol{a}\left(\theta_0 + \Delta\theta, \varphi_0 + \Delta\varphi, \widetilde{f_{\mathrm{D}}}\right) : \sqrt{\Delta^2\,\theta + \Delta^2\,\varphi} \leq \zeta_p, \left|\widetilde{f_{\mathrm{D}}}\right| \leq \Delta_{\mathrm{fD}}\right\} \tag{11}$$

where $\zeta_p$ is the angular uncertainty radius from Section II-E and $\Delta f_{\mathrm{D}}$ is the residual Doppler bound from Section II-B. The worst-case inequality

$$\mathrm{Re}\{\boldsymbol{w}^{\mathrm{H}} a'\} \geq \nu' \|\boldsymbol{w}\| + 1, \quad \forall a' \in \mathcal{U} \tag{12}$$

raises the question of what augmented worst-case bound absorbs both angular and Doppler uncertainty. Lemma 1, stated and proved in Appendix A, answers it: the two collapse into the single bound $\nu'$

$$\nu' = \nu_{\text{angle}} + \frac{\pi|\Delta f_{\boldsymbol{D}}|T_{\max}}{\sqrt{3}} \tag{13}$$

in which $\nu_{\text{angle}}$ is the worst-case bound for the angular uncertainty alone, obtained by the classical linearisation of the spherical-cap set (11), and $T_{\max}$ is the delay spread of the element sampling schedule, that is, the largest difference between the sampling instants of any two elements. For a planar array whose elements are sampled simultaneously $T_{\max} = 0$, the Doppler term vanishes identically, and (13) reduces to the angular constraint; a non-zero contribution arises only under subarray-sequential sampling. The bound therefore enters the active set through the primary-user row alone, adding no constraint columns and leaving the per-snapshot complexity of Section V-D unchanged. Evaluated at the 500 Hz residual Doppler bound of Table I, the Doppler term of (13) is 0.0009 for a sampling-schedule spread of 1 μs, 0.009 at 10 μs and 0.09 at 100 μs. Against the angular bound of 0.5 used in Section V-A, that is under two percent up to 10 μs, and the two are equal only at a spread near 0.55 ms, more than half the 1 ms slot of Table I.

### *B. Adjacent-Satellite Interference as Dynamic Null Constraints (C2)*

Consider the reference satellite's receive array and the set $\mathcal{K}(t)$ of adjacent satellites whose users transmit on overlapping uplink frequency resources at time $tj \in \mathcal{K}(t)$. Each such satellite serves its own ground terminals, and those terminals radiate on the same uplink resources. Fig. 1 shows the geometry. Because the link under study is an uplink, the direction-of-arrival of the leaked interference at the reference array is set by the direction from the interfering ground terminal to the reference satellite, expressed in the reference satellite's body frame. It is not set by the direction from the served user to the adjacent satellite, which describes a different ray and does not intersect the reference array. We denote by the body-frame arrival direction of the co-channel terminal associated with adjacent satellite $j$, obtained by transforming that terminal's position into the reference satellite's frame at snapshot k. The physically meaningful suppression target is the magnitude of the projected interference, so each such direction is modeled as a magnitude null constraint

$$\left|\boldsymbol{w}^{\mathrm{H}}\boldsymbol{a}(\theta_j, \varphi_j)\right| \leq \gamma_j \|\boldsymbol{w}\|, \quad j \in \mathcal{K}(t) \tag{14}$$

where $\gamma_j$ is the target null depth, typically 0.1, corresponding to $-20$ dB relative to the main lobe. Prescribed-null pattern synthesis has a long lineage in the array literature: Steyskal et al. [39] compare null-control architectures and their pattern consequences, Er [40] treats prescribed broad nulls, and Vescovo [41] examines when null constraints and dynamic-range constraints can be satisfied jointly. Those formulations place nulls in a fixed pattern-synthesis problem, whereas here the null set is admitted and retired per snapshot alongside a worst-case gain constraint. Constraint (14) is an upper bound on a modulus, whereas the gain-preservation constraints of (5) are lower bounds on a real part. The formulation of [32] admits only the latter. Lemma 2 establishes the reduction that lets both classes share one active set, one Gram system and one multiplier sign condition. That is what makes the dynamic null mechanism implementable at the complexity of Section V-D rather than at that of a general-purpose conic solver.

The adjacent satellite identifies which ground terminal is co-channel; it is not itself an arrival direction. Rule R1 admits a terminal when its angular separation from boresight falls inside the cone of $\Theta$.

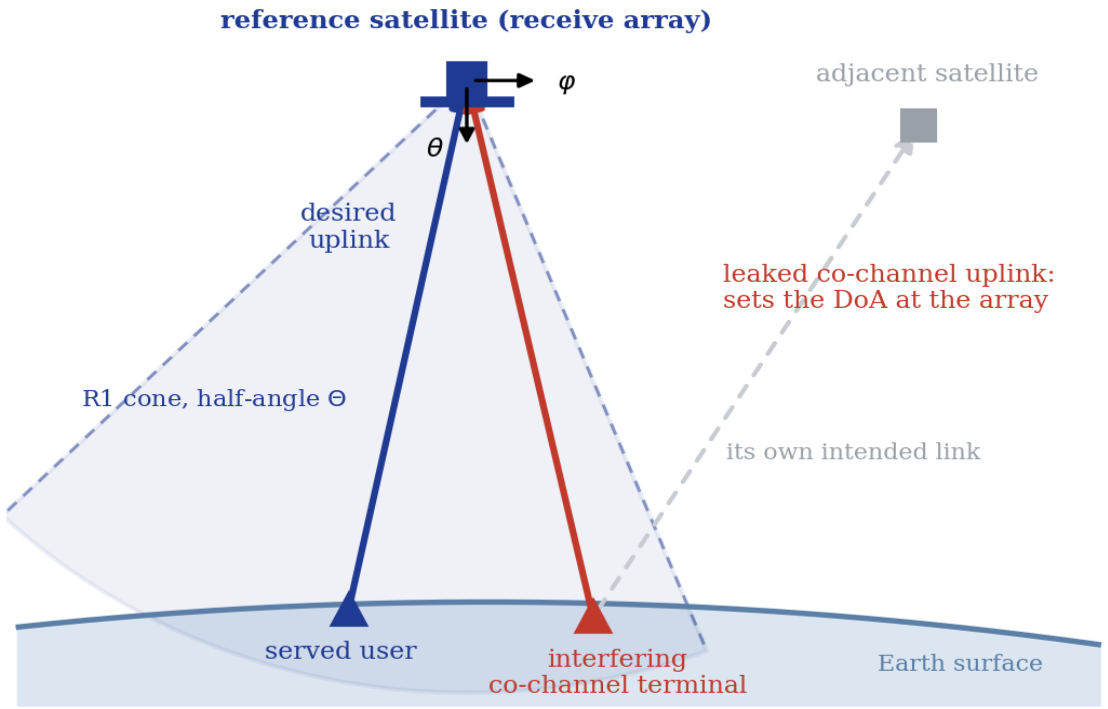

Fig. 1. Uplink interference geometry in the reference satellite's body frame $(\theta, \varphi)$. Red: the leaked co-channel ray that sets the arrival direction at the array. Shaded: the R1 admission cone of $\Theta$ about boresight.

Three properties follow, and together they answer the questions that the mixed formulation raises. First, the surrogate is a per-snapshot linearization, exact at the current iterate but not a global relaxation. The magnitude set $\{\boldsymbol{w}: |\boldsymbol{w}^H \boldsymbol{l}_j| \leq \gamma_j\|\boldsymbol{w}\|\}$ is not convex: with the column aligned to the first axis and $\gamma_j = 0.1$, the points (0.1, 1) and (0.1, −1) both satisfy it while their midpoint (0.1, 0) does not, so no supporting-hyperplane argument is available. The linear constraint of Lemma 2 coincides with (14) at the alignment point and constrains the real part rather than the modulus elsewhere. Any $\boldsymbol{w}$ satisfying it therefore satisfies (14) at that point, with the guarantee re-established each snapshot rather than held globally. Because the algorithm re-aligns every snapshot, the conservatism does not accumulate. Second, the deficit differs by class. Gain constraints use $\boldsymbol{d}_i = \nu_i\|\widetilde{\boldsymbol{w}}\| + 1 - \mathrm{Re}\{\widetilde{\boldsymbol{w}}^H \boldsymbol{l}_i\}$, carrying the distortionless offset; null constraints use the homogeneous $\boldsymbol{d}_j = |\widetilde{\boldsymbol{w}}^{\mathrm{H}} \boldsymbol{l}_j| - \gamma_j\|\widetilde{\boldsymbol{w}}\|$, with no offset, because (14) prescribes no minimum response. Retaining the offset in a null row would enforce $\mathrm{Re}\{\widetilde{\boldsymbol{w}}^H \boldsymbol{l}_j\} \leq \gamma_j\|\widetilde{\boldsymbol{w}}\| - 1$, a shifted half-space that is not (14). Third, a deficit is by definition the amount by which a response must be raised, so a satisfied constraint has deficit zero and never a negative value; since $\boldsymbol{\tau} \geq 0$ is imposed after the Gram solve, a negative entry would perturb the multipliers of every binding constraint. Feasibility across birth and death follows from the same argument. Admission at zero multiplier (R2) leaves the corrected iterate unchanged at the admission snapshot, and retirement (R3) removes a column whose multiplier has already decayed to its bound. Neither event moves the iterate outside the feasible set of the remaining constraints.

As the constellation moves, the set $\mathcal{K}(t)$ evolves on a second-scale timescale. The following five rules govern the birth, retention, and retirement of null constraints, ensuring that the active set $\mathcal{A}(t)$ remains small even when many adjacent satellites are nominally visible.

R1) Visibility test. At each snapshot $k$, the co-channel terminal associated with adjacent satellite $j$ is admitted if its body-frame arrival direction $\Delta\theta_j(k)$ lies within the reference array’s coverage cone of half-angle $\Theta_{\mathrm{b}}$ (typically 5–10°) about boresight. The test applies to the arrival direction of the interfering terminal, not to the direction of the adjacent satellite; the adjacent satellite’s ephemeris and scheduling information identify which terminals are co-channel.

R2) Birth admission. When satellite $j$ first satisfies R1 at snapshot $k_{\mathrm{birth}}$, its null constraint $|\boldsymbol{w}^{\mathrm{H}} \boldsymbol{\ell}_j| \leq \gamma_j \|\boldsymbol{w}\|$ is added to the active set $\mathcal{A}(k_{\mathrm{birth}})$. The corresponding Lagrange multiplier is initialized to $\tau_j = 0$; the adaptive Newton step at the same snapshot then drives the projected interference toward the null target through the phase-aligned linearization described above.

R3) Death (retirement). Satellite $j$ is retired when $\Delta\theta_j(k)$ exceeds the exit threshold $\Theta_{\mathrm{death}} = \Theta_{\mathrm{birth}} + \Delta_{\mathrm{hyst}}$, with default hysteresis margin $\Delta_{\mathrm{hyst}} = 1°$. On retirement, the corresponding column $\boldsymbol{\ell}_j$ and its multiplier $\tau_j$ are removed from $\mathcal{A}$. The transient effect on $\boldsymbol{w}(k)$ is bounded by $\|\boldsymbol{\Delta w}\| \leq \|\boldsymbol{\ell}_j\| \cdot \tau_j$, which is small because departing satellites have already been driven to tight null compliance (their target $\gamma_j$ is near-zero).

R4) Hysteresis margin. The non-zero $\Delta_{\mathrm{hyst}}$ prevents thrashing when $\Delta\theta_j(k)$ oscillates near the threshold (e.g., during low-elevation transits).

R5) Orphan handling. If retirement of satellite $j$ leaves the active set empty (no neighbors and no other adjacent satellites in cone), $\mathcal{A}$ is reset to the primary constraint only and the algorithm proceeds with single-beam worst-case operation.

The five rules above are mechanically realized by Steps 5–6 of Algorithm 1 (Section V), which compute the visibility update and constraint-matrix assembly each snapshot. No additional warm-start or orphan-handling logic is required beyond what the active-set algorithm of [32] already provides; the LEO contribution of C2 is the specific birth/death thresholds (R1, R3, R4) and the multiplier initialization rule (R2) tailored to LEO constellation geometry.

### *C. Regulatory Constraints as a Special Case*

ITU Article 22 [11] imposes equivalent power flux density (EPFD; see ITU-R S.1503 [42] for the conformance computation methodology) limits on emissions toward protected systems. EPFD is a transmit-side quantity and is not altered by a receive beamformer; what a receive beamformer can do is protect the reciprocal directions, so we treat the regulatory mask as defining protected receive directions $\Theta_{\mathrm{reg}}$. Each protected region maps to a magnitude null constraint of the form (14) with $\gamma_j \leq \gamma_{\mathrm{EPFD}}$, where $\gamma_{\mathrm{EPFD}}$ is computed from the regulatory mask. These regulatory constraints enter $\mathcal{A}$ through the same active-set machinery as the dynamic null mechanism, with the additional structural property that they are persistent (no birth/death) and primary-protected (never preempted by R5).

### *D. Composite Constraint Matrix for LEO-AS-RAB*

Assembling C1 and C2, the instantaneous constraint matrix of LEO-AS-RAB partitions as

$$\boldsymbol{L}(t) = [\boldsymbol{L}_{\mathrm{U}}(t) \mid \boldsymbol{L}_{\mathrm{G}}(t) \mid \boldsymbol{L}_{A}(t)] \tag{15}$$

where $\boldsymbol{L}_{\mathrm{U}}(t)$ is the primary-user steering vector (single column, angle–Doppler bound $\nu'_{\mathrm{U}}$ from Lemma 1), $\boldsymbol{L}_{\mathrm{G}}(t)$ contains the grid-neighbor reactive constraints ($N_{\mathrm{G}}$ columns), and $\boldsymbol{L}_{\mathrm{null}}(t)$ contains the active null columns derived from R1–R5 above.

$$\boldsymbol{\nu}(t) = [\boldsymbol{\nu}_{\mathrm{U}} \mid \boldsymbol{\nu}_{\mathrm{G}} \mid -\gamma_{A}(t)] \tag{16}$$

where the negative sign on the adjacent-satellite block reflects the null-direction conversion of Section IV-C. Section V develops the corresponding algorithmic machinery.

## V. PROPOSED LEO-AS-RAB ALGORITHM

This section assembles the algorithm of Section III with the LEO-specific formulation of Section IV into the proposed LEO-AS-RAB beamformer. Algorithm 1 presents the per-snapshot pseudocode. Subsequent subsections address initialization, the $\nu$-adaptation refinements needed for the angle–Doppler bound and the dynamic null constraints, and the per-snapshot complexity analysis.

### *A. Initialization and Warm Start*

At user acquisition (ephemeris-predicted line-of-sight first crossing the elevation threshold), the primary constraint column is initialized to the nominal user steering $\boldsymbol{\ell}_1^{(0)} = \boldsymbol{a}(\theta_0, \varphi_0)$ in the satellite body frame. The initial weight is the conjugate-beamforming solution on the primary

$$\boldsymbol{w}^{(0)} = \frac{\boldsymbol{a}_0}{\|\boldsymbol{a}_0\|}, \quad \boldsymbol{a}_0 = \boldsymbol{a}(\theta_0, \varphi_0) \tag{17}$$

which satisfies the primary worst-case constraint on the first snapshot under Lemma 1. The sample covariance is seeded with $\boldsymbol{R}^{(0)} = {\sigma^2}_n \boldsymbol{I}_M$, where ${\sigma^2}_n$ is the receiver noise variance from the nominal link budget. The adaptive bounds ${\nu^{(0)}}_{\mathrm{U}}$ and ${\nu^{(0)}}_{\mathrm{G}}$ are initialized at $0.5$ (single-element uncertainty radius) and refined per (9) after a $50$-snapshot warm-up.

### *B. Joint Angle–Doppler Bound Adaptation*

The eigenstructure update (9) is applied to each constraint group (primary, grid neighbors, adjacent-satellite nulls) independently, with group-specific scaling: the primary user uses the angle–Doppler augmented bound $\nu'_{\mathrm{U}}$ (Lemma 1, with $\Delta f_{\mathrm{D}}$ from Section II-B); grid neighbors use a shared angular bound $\nu_{\mathrm{G}}$; adjacent-satellite nulls use the regulatory or operational target $\gamma_j$ (typically 0.1; under the unit-modulus steering convention of (3) together with the distortionless primary row of (5), this is −20 dB relative to the primary response; tightened to $\gamma_{\mathrm{EPFD}}$ for ITU Article 22 directions per Section IV-C).

## *C. LEO-AS-RAB Pseudocode*

Algorithm 1 consolidates the covariance recursion of Section III, the angle–Doppler bound augmentation of Section IV-A (Lemma 1), and the dynamic adjacent-satellite null mechanism of Section IV-B (rules R1–R5) into a single per-snapshot update loop. The algorithm receives the current ephemeris of the reference satellite and all visible adjacent satellites, the user position, carrier and pilot parameters, and outputs the updated weight vector w(k+1) at each uplink reception slot. Steps 1–3 perform the covariance update and adaptive Newton step; Steps 4–5 evaluate the angle–Doppler bound and update the visibility set; Steps 6–10 assemble the composite constraint matrix, test for violations, and solve the active-set projection; Step 11 applies the corrected weight to the next slot.

**Algorithm 1** *LEO-AS-RAB: LEO Active-Set Robust Adaptive Beamformer*

Input: ephemeris of the reference satellite and of visible adjacent satellites; body-frame arrival directions of the co-channel interfering terminals associated with those satellites, from inter-satellite scheduling exchange or estimated on-board; user position $\boldsymbol{p}_{\mathrm{u}}$; carrier $f_{\mathrm{c}}$; initial bounds ${\nu^{(0)}}_{\mathrm{U}}, {\nu^{(0)}}_{\mathrm{G}}$; null depths $\gamma_j$; cone threshold $\Theta_{\mathrm{int}}$; forgetting factor $\eta$.

1. Initialize $\boldsymbol{R}^{(0)} = {\sigma^2}_n \, \boldsymbol{I}_M$, $\boldsymbol{w}^{(0)}$ per (17), $\nu_{\mathrm{U}} = {\nu^{(0)}}_{\mathrm{U}}$, $\nu_{\mathrm{G}} = {\nu^{(0)}}_{\mathrm{G}}$, $\mathcal{K}(0) = \emptyset$, snapshot index $k = 0$.
2. Acquire snapshot $\boldsymbol{x}(k)$ and update $\boldsymbol{R}(k) = \eta \, \boldsymbol{R}(k-1) + \boldsymbol{x}(k) \, \boldsymbol{x}^{\mathrm{H}}(k)$.
3. Adaptive Newton step $\tilde{\boldsymbol{w}} = \boldsymbol{w} - \mu \, \boldsymbol{R} \, \boldsymbol{w}$ per (6).
4. Update the angle–Doppler bound $\nu_{\mathrm{U}}$ and grid-neighbor bounds $\nu_{\mathrm{G}}$ via (9) every 30 snapshots after a 50-snapshot warm-up.
5. For each grid neighbor $\boldsymbol{\ell}_j$, evaluate the reactive violation condition $\mathrm{Re}\{\tilde{\boldsymbol{w}}^{\mathrm{H}} \, \boldsymbol{\ell}_j\} < \nu_j \, \|\tilde{\boldsymbol{w}}\| + 1$. The primary $\boldsymbol{\ell}_{\mathrm{U}}$ is always included in $\mathcal{A}$.
6. Visibility update: admit into $\mathcal{K}(k)$ any adjacent satellite whose angular separation to the reference is below $\Theta_{\mathrm{int}}$; retire satellites that exit the cone threshold with hysteresis margin per R4.
7. Form the composite constraint matrix $\boldsymbol{L}(k)$ per (15) and bound vector $\nu(k)$ per (16).
8. Evaluate violation for each candidate $\boldsymbol{\ell}_j \in \boldsymbol{L}(k) \setminus \{\boldsymbol{\ell}_{\mathrm{U}}\}$; add to $\mathcal{A}$ if $\mathrm{Re}\{\tilde{\boldsymbol{w}}^{\mathrm{H}} \, \boldsymbol{\ell}_j\} < \nu_j \, \|\tilde{\boldsymbol{w}}\| + 1$ (for primary/grid) or, after phase-aligning the candidate so that $\tilde{\boldsymbol{w}}^{\mathrm{H}} \, \boldsymbol{\ell}_j$ is real and non-negative, if $\mathrm{Re}\{\tilde{\boldsymbol{w}}^{\mathrm{H}} \, \boldsymbol{\ell}_j\} > \gamma_j \, \|\tilde{\boldsymbol{w}}\|$ (for nulls; the phase alignment makes this the supporting hyperplane realization of the magnitude bound (14)).
9. If $\mathcal{A} = \{\boldsymbol{\ell}_{\mathrm{U}}\}$ only, accept $\boldsymbol{w}(k+1) = \tilde{\boldsymbol{w}}$ and skip to Step 11.
10. Assemble $\boldsymbol{L}_{\mathcal{A}}$ and compute the deficit vector $\boldsymbol{d}$ via the definition below (8).
11. Solve $\mathrm{Re}\{{\boldsymbol{L}_{\mathcal{A}}}^{\mathrm{H}} \, \boldsymbol{L}_{\mathcal{A}}\} \, \tau = \boldsymbol{d}$, clip $\tau \leftarrow \max(\tau, 0)$, update $\boldsymbol{w}(k+1) = \tilde{\boldsymbol{w}} + \boldsymbol{L}_{\mathcal{A}} \, \tau$, clip $\|\boldsymbol{w}(k+1)\| \leq 2\sqrt{M}$.
12. $k \leftarrow k + 1$; return to the covariance update at the top of the per-snapshot loop. Initialization is performed once, before the loop, and is not repeated.

Output: $\boldsymbol{w}(k)$ applied to the next uplink reception slot.

## *D. Per-Snapshot Complexity*

The dominant costs of Algorithm 1 are, per snapshot: (i) the rank-one covariance update in Step 1 at $\mathcal{O}(M^2)$ flops; (ii) the adaptive Newton gradient in Step 2 at $\mathcal{O}(M^2)$; (iii) the neighbor-violation and visibility updates in Steps 4–5 at $\mathcal{O}(N_{\mathrm{G}} + |\mathcal{K}|)$; (iv) the active-set assembly in Steps 6–7 at $\mathcal{O}(N \, M)$, with $N = 1 + N_{\mathrm{G}} + |\mathcal{K}(k)|$ the total candidate count; and (v) the dual-space projection in Steps 9–10 at $\mathcal{O}(|\mathcal{A}|^2 \, M + |\mathcal{A}|^3)$. Aggregating,

$$C_{\mathrm{per-snap}} = \mathcal{O}(M^2 + |\boldsymbol{A}|^2 \, M + |\boldsymbol{A}|^3) \tag{18}$$

which, for typical operating points $|\mathcal{A}| \leq 5$ and $M \in \{64, 256, 1024\}$, reduces to the covariance-dominated regime $\mathcal{O}(M^2)$. The complete complexity comparison is tabulated in Section VI-A.

## *E. Geometric Interpretation*

In order to further illustrate the LEO-AS-RAB algorithm, it is exemplified using a geometric interpretation. Fig. 2 represents the geometric illustration for the proposed adaptive beamforming implementation using a simplified 2D case, generalizing the single-constraint geometry to the multi-constraint LEO regime. The vector $OA = \boldsymbol{a}_{\mathrm{d}}$ represents the presumed primary-user steering vector $\boldsymbol{a}_{\mathrm{d}}$. The vector $OF = \boldsymbol{\ell}_j$ represents the adjacent-satellite direction toward which a magnitude null is enforced through constraint (14). The concentric ellipses represent the unconstrained minimum-variance cost function $\boldsymbol{w}^{\mathrm{H}} \boldsymbol{R} \, \boldsymbol{w}$, and the centre of these ellipses is the trivial zero solution that minimises this cost function. The blue-shaded cone around $OA$ depicts the worst-case feasibility region $\mathrm{Re}\{\boldsymbol{w}^{\mathrm{H}} \, \boldsymbol{a}_{\mathrm{d}}\} \geq \zeta \, \|\boldsymbol{w}\| + 1$ within which the weight vector must remain to preserve gain toward the user under angular and Doppler uncertainty. The red-shaded cone around $OF$ depicts the forbidden region in which the weight vector would radiate into the adjacent-satellite direction beyond the regulatory threshold $\gamma_j$.

The vector $OB = \boldsymbol{w}(k)$ represents the LEO-AS-RAB weight vector $\boldsymbol{w}(k)$ at snapshot $k$. Assuming that $\boldsymbol{w}(k)$ satisfies both constraints simultaneously, the forthcoming update of the unconstrained minimum-variance weight vector is computed as $\tilde{\boldsymbol{w}}(k+1) = \boldsymbol{w}(k) - \mu(k) \, \boldsymbol{R}(k) \, \boldsymbol{w}(k)$, that is, $OC = OB + BC$. As depicted in Fig. 2, the vector $BC$ represents the negative gradient of the minimum-variance cost function, which is perpendicularly inward inside the contours and towards the centre of the ellipses. When the subsequent vector $OC$ does not satisfy the worst-case constraint, so that the iterate has crossed below the lower boundary of the WC cone in the figure, the active-set condition is met, and the constraint $OA$ is admitted into the active set $\mathcal{A}$. The Lagrange-multiplier vector $\boldsymbol{\tau}$ is then obtained by solving an $|\mathcal{A}|$-dimensional real-valued linear system (typically $|\mathcal{A}| \leq 5$ in the LEO regime, comprising one primary constraint plus the small number of adjacent-satellite nulls currently visible in the cone). The corrected weight $OD = \boldsymbol{w}(k+1)$ is generated by adding the vector $CD = \boldsymbol{L}_{\mathcal{A}} \, \tau$, which lies in the column span of the active constraint matrix and is therefore parallel to $\boldsymbol{a}_{\mathrm{d}}$ in the present single-binding-constraint configuration, to the vector $OC$, that is, $OD = OC + CD$. The resulting weight vector $OD$ satisfies the worst-case constraint with equality and lies exactly on the WC cone boundary.

The two constraint families play complementary roles. The WC primary constraint prevents the weight vector from collapsing to the trivial zero solution. It does so by maintaining a distortionless response over the set of possible primary steering vectors controlled by the WC parameter $\zeta$, while the magnitude null constraint prevents the weight vector from radiating into the adjacent-satellite direction $\boldsymbol{\ell}_j$ beyond the regulatory threshold $\gamma_j$. The active-set mechanism recognises that only a small subset of the candidate constraints is binding at any snapshot: typically the primary direction plus zero to four visible adjacent-satellite nulls under the operational geometry of Section II. The corrective step $\boldsymbol{L}_{\mathcal{A}}\,\tau$ requires only an $|\mathcal{A}|$-dimensional solve rather than the full $M$-dimensional projection. This is the geometric origin of LEO-AS-RAB’s $\mathcal{O}(M^2 + |\mathcal{A}|^2 M)$ per-snapshot complexity. The $M^2$ term comes from the rank-one covariance update and the Newton step $-\mu Rw$, and the $|\mathcal{A}|^2 M$ term comes from forming and solving the active-set linear system. Both terms remain orders of magnitude below the full $\mathcal{O}(M^{3.5})$ SDP and $\mathcal{O}(M^3)$ SOCP costs at deployment scale.

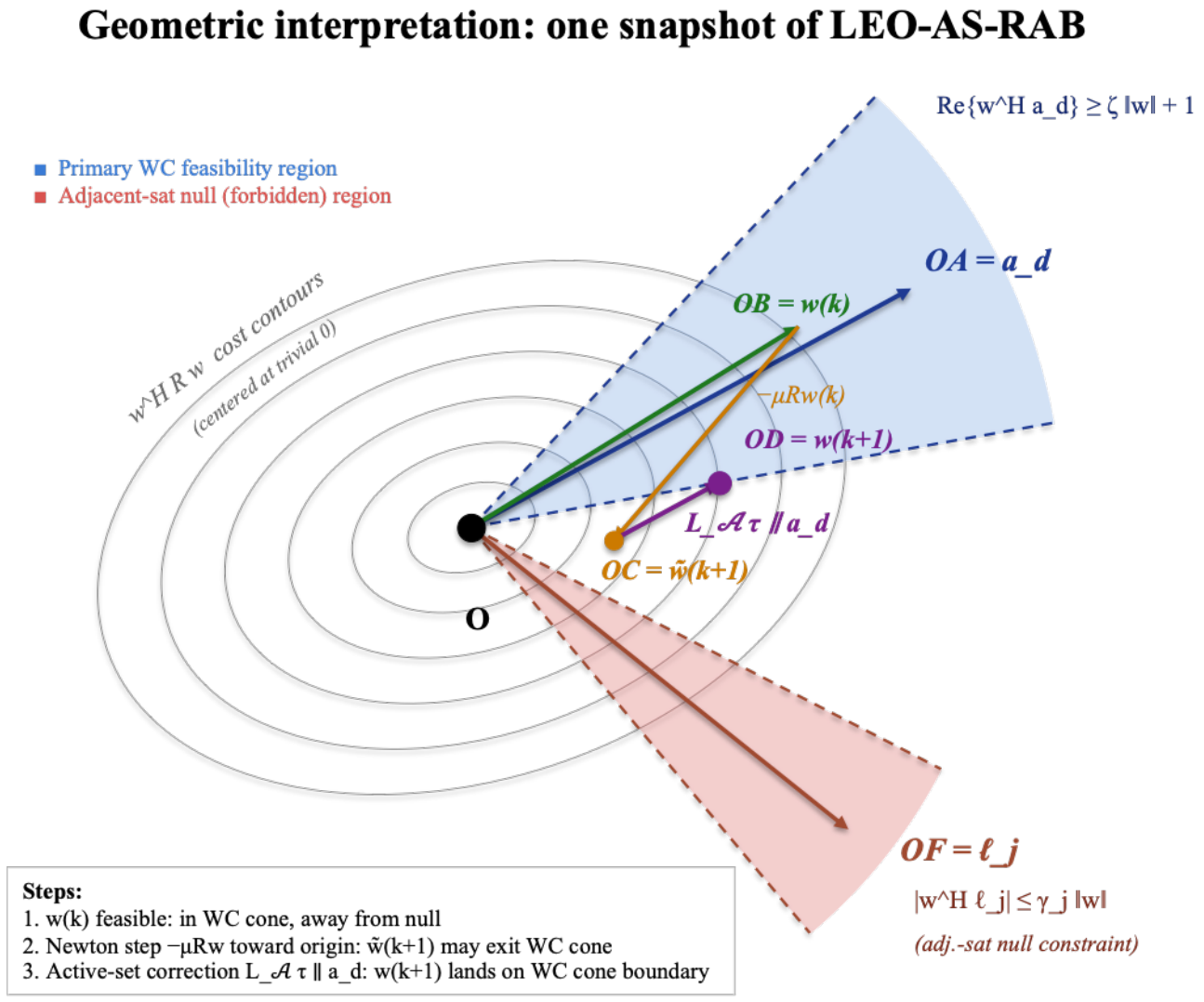

Fig. 2. Geometric interpretation of LEO-AS-RAB at one snapshot

## VI. Space-Grade Feasibility Analysis

This section translates the algorithmic complexity of (18) into concrete throughput, memory, and numerical-precision requirements and compares LEO-AS-RAB against the typical compute envelope of radiation-hardened space-grade processors. The analysis is representative rather than vendor-specific; actual mission implementations will benchmark against the chosen flight processor and its qualified toolchain.

### *A. Complexity Comparison with SDP, SOCP, and Conjugate Baselines*

Table II lists per-update flop counts for LEO-AS-RAB and the principal alternatives at $M \in \{64, 256, 1024\}$, representative of small-satellite, 6G NTN, and gateway-class arrays. The rate-limiting operations for LEO-AS-RAB are the rank-one covariance update ($\mathcal{O}(M^2)$), the adaptive Newton step ($\mathcal{O}(M^2)$), and the dual-space projection ($\mathcal{O}(|\mathcal{A}|^2 M + |\mathcal{A}|^3)$), each well-suited to fixed-point or single-precision SIMD execution. All counts in Table II are real floating-point operations under an explicit convention: one complex multiply-accumulate is eight real operations, one complex multiply is six, and Hermitian structure is exploited where it exists. Interior-point costs assume 25 iterations at the per-iteration linear-algebra cost of the corresponding cone program. The counts are analytical, not measured.

TABLE II
PER-UPDATE COMPUTATIONAL COST (MFLOP/UPDATE) AT $M \in \{64, 256, 1024\}, |\mathcal{A}| = 5$

| Algorithm | M=64 | M=256 | M=1024 |
|---|---|---|---|
| Conjugate BF [operational] | 0.002 | 0.008 | 0.031 |
| Grid-of-beams (16 beams) | 0.039 | 0.156 | 0.623 |
| MMSE (exact inverse) | 0.732 | 45.3 | 2,872 |
| SOCP robust LEO [14] | 17.5 | 1,118 | 71,600 |
| SDP robust LEO [12] | 52.4 | 6,711 | $8.59 \times 10^5$ |
| AS-RAB, angle-only | 0.087 | 1.331 | 21.1 |
| LEO-AS-RAB (proposed) | 0.096 | 1.364 | 21.2 |

At $M = 256$ the LEO-AS-RAB per-update cost is 1.36 mega floating-point operations (MFLOP), roughly three orders of magnitude below both SDP and SOCP; it is governed by the covariance update and dual-space projection; the C1 bound augmentation is essentially free (a single scalar update). Updating at 10 Hz yields 13.6 MFLOP/s sustained for one beam. The budget of Table III assumes 32 simultaneous user beams, giving 435 MFLOP/s. That exceeds the 200 MFLOP/s datasheet peak of RAD750-class processors, so a 32-beam payload needs HPSC-class or FPGA hardware. These are datasheet-peak comparisons; Section VI-B derates them for sustained efficiency, and benchmarking on a qualified flight toolchain remains required for mission qualification. Coherence-time-normalized comparison. SDP and SOCP baselines are typically solved once per CSI coherence interval rather than per snapshot. Taking a representative coherence interval of $\approx 1$ s (10 snapshots at the LEO-AS-RAB update cadence), LEO-AS-RAB’s cumulative cost is 13.6 MFLOP per beam while SDP and SOCP each pay one solve, giving normalized ratios of $\approx 12{,}300\times$ (SDP) and $\approx 490\times$ (SOCP) rather than the per-snapshot ratios of $\approx 4900\times$ and $\approx 820\times$. The coherence-normalized comparison still establishes the order-of-magnitude advantage of the active-set algorithm, with the additional benefit that LEO-AS-RAB’s per-snapshot updates absorb residual within-coherence-interval geometry drift, which one-shot SDP/SOCP solves cannot.

### *B. Space-Grade Processor Budgets*

Table III summarizes peak floating-point throughput for representative flight-qualified processors alongside the LEO-AS-RAB sustained requirement. The comparison is normalized to single-precision floating-point operations, which Section VI-C shows is sufficient for the numerical stability of Algorithm 1.

The utilization figures in Table III divide the continuous throughput the algorithm requires by datasheet peak, which overstates what a flight processor delivers on this workload. The covariance recursion $\boldsymbol{R}_k = \eta \boldsymbol{R}_{k-1} + \boldsymbol{x}_k \boldsymbol{x}_k^{\mathrm{H}}$ touches $2M^2$ complex words while performing $8M^2$ real operations, an arithmetic intensity of 0.5 operations per byte in single precision. The recursion is bandwidth-bound rather than throughput-bound once the per-beam covariances exceed cache, as they do at 32 beams, so peak floating-point rate is the wrong denominator for it.

Measured at $M = 256$ in single precision, the covariance update runs in 177 μs, the trust-region product $\boldsymbol{Rw}$ in 14 μs, and Gram assembly, regularization and the active-set solve together in 24 μs, giving 215 μs for 1.10 MFLOP. That is 5.1 GFLOP/s against 106 GFLOP/s measured for a $1024 \times 1024$ dense matrix product in the same precision on the same desktop host, so the kernel sustains 4.8 percent of achievable peak. Double precision costs 2.6 times the time and halves the arithmetic intensity.

These three kernels are not the complete update. The full per-snapshot step also assembles the steering columns, forms a second matrix-vector product and, every thirtieth snapshot, extracts the dominant eigenvector of the covariance. Section III-C specifies power iteration for that extraction, which is $O(M^2)$ and adds a few tens of microseconds per snapshot. The reference implementation instead calls a full Hermitian eigendecomposition, measured at 19.5 ms, or 651 μs amortized per snapshot, three times the three kernels above, so the implemented cost is dominated by a term that the analytic count of (18) and the 1.36 MFLOP of Table II both exclude. The complexity claim holds for the algorithm as specified; closing the gap is an implementation change, not a change to the method.

Three further factors apply on flight hardware and are captured by none of the figures above: error detection and correction on memory, which consumes bandwidth on exactly the traffic that limits this kernel; clock derating for thermal and radiation margin; and task switching between the beams of a multi-beam payload. Combining the measured efficiency with an allowance for these three gives a usable throughput of a few percent of datasheet peak on a scalar flight processor. We do not convert that into a beam count, because the efficiency was measured on a desktop host whose cache and memory hierarchy differ from any flight part, and the allowance is an assumption rather than a measurement. The qualitative consequence is the one that matters. Taking the measured efficiency, the allowance above and the periodic eigendecomposition together, the usable margins in Table III are more than two orders of magnitude below what datasheet peak suggests. On that basis the HPSC entry does not carry 32 beams at $M = 256$ and a 10 Hz update rate, and the RAD750 [43] and GR740 entries move further into infeasibility.

Fabric-based parts are limited differently. The sustained data rate the recursion requires is 336 MB/s in single precision for 32 beams at 10 Hz, which is well within the on-chip bandwidth of the radiation-tolerant Kintex UltraScale [44] and the PolarFire SoC, so those entries retain large margin. None of this replaces measurement on a qualified flight toolchain with the radiation-hardened memory subsystem in place. That measurement is outside the scope of this work and remains the step before an on-board implementation claim can be made.

TABLE IIISPACE-GRADE PROCESSOR THROUGHPUT AND LEO-AS-RAB UTILIZATION AT DATASHEET PEAK

| Processor | Peak SP FLOPS | LEO-AS-RAB @ M=256, 10 Hz, 32 user-beams |
| --- | --- | --- |
| BAE RAD750 (200 MHz PPC) | 200 MFLOPS | 218% — exceeds budget at 32 beams |
| NASA HPSC (RISC-V octa-core) | ~10 GFLOPS | 4.4% utilization |
| Xilinx RT Kintex US (DSP) | ~400 GFLOPS | 0.11% utilization |
| Microchip PolarFire SoC (flight) | ~50 GFLOPS | 0.87% utilization |
| Cobham GR740 (quad-LEON4) | 400 MFLOPS | 109% — exceeds budget at 32 beams |

### *C. Memory Footprint and Precision*

The dominant data structures are the complex covariance $\boldsymbol{R}$ ($M \times M$ Hermitian), the constraint matrix $\boldsymbol{L}(k)$ and its sub-blocks indexed by $\mathcal{A}$, the multiplier vector $\boldsymbol{\tau}$ over $\mathcal{A}$, and the visibility/scheduling table over $\mathcal{K}(t)$. Working-set memory at single precision is

$$S_{\mathrm{mem}} = [M^2 + (1 + N_{\mathrm{G}} + |\boldsymbol{K}(t)|)M + |\boldsymbol{A}|^2] \cdot b \tag{19}$$

bytes, with $b = 8$ for single-precision complex (4-byte real part × 2) and $b = 16$ for double-precision. For $M = 256$, $N_{\mathrm{G}} = 8$ grid neighbors, and $|\mathcal{K}(t)| \leq 5$ adjacent satellites, the working set fits within 0.55 MB at single precision and 1.11 MB at double precision, well within the on-chip SRAM available on RAD750-class flight processors.

On numerical precision, single-precision IEEE 754 suffices provided (i) the Gram matrix is regularized with diagonal load $10^{-5}\,\mathrm{tr}\{\boldsymbol{L}_{\mathcal{A}}{}^{\mathrm{H}}\,\boldsymbol{L}_{\mathcal{A}}\}\,/\,|\mathcal{A}|$ to bound the condition number, and (ii) the covariance recursion uses a forgetting factor $\eta \leq 0.99$ so that $\boldsymbol{R}(k)$ remains well-conditioned across the pass. The dual-space algorithm's scaling-invariance (Property 1, Section III-D) means that absolute power levels do not need to be tracked, removing one common source of fixed-point overflow.

## VII. SIMULATION RESULTS

The proposed LEO-AS-RAB algorithm is evaluated in Scenario A (single-pass, stationary user), which establishes the primary empirical claims. All figures and numbers reported in Section VII derive from this scenario. Common parameters: carrier $f_{\mathrm{c}} = 20\ \mathrm{GHz}$ (Ka-band uplink); thermal noise variance $\sigma^2{}_n$ normalized to 1; primary-user power 5 dB above noise; per-interferer power 15 dB above noise; angular uncertainty radius 0.5°; CSI uncertainty 10%; residual Doppler $\bar{\Delta} = 500\ \mathrm{Hz}$; slot duration 1 ms with 16 snapshots per slot; pass duration 80 s. Sample-size disclosure. Primary results use 50 Monte Carlo seeds at $M = 64$ $M = 256$ (high-elevation portion of the pass), corresponding to 4 050 algorithm-snapshot evaluations per algorithm. Reported ± ranges are seed-level standard deviations, and every claimed difference is also reported as a paired bootstrap mean with a 95% confidence interval computed over 2 000 resamples of the seed-level differences. Every claimed difference is reported with a paired bootstrap mean and a 95% confidence interval over 5 000 resamples, so significance is stated from the interval rather than asserted. A larger campaign would tighten those intervals.

### *A. Baselines and Performance Metrics*

Six baselines are evaluated alongside LEO-AS-RAB:

*B1) Conjugate beamforming:* $\boldsymbol{w} = \frac{\boldsymbol{a}(\theta_0,\varphi_0)}{\sqrt{M}}$. Conjugate beamforming is representative of the class used in early large constellations; the algorithms actually deployed by any specific operator are not publicly documented and no claim is made about them here.

*B2) Grid-of-beams:* a fixed 16-beam codebook with best-beam selection, representative of transparent-payload systems.

*B3) MMSE beamforming:* $\boldsymbol{w} = \frac{\boldsymbol{R}^{-1}\,\boldsymbol{a}}{\boldsymbol{a}^{\mathrm{H}}\,\boldsymbol{R}^{-1}\,\boldsymbol{a}}$, assuming perfect CSI, as a non-robust upper reference.

*B4) AS-RAB, angle-only:* the active-set robust LCMV algorithm of [32] with constraints updated each snapshot to reflect current geometry, but with the adjacent-satellite null constraints removed. Naming the ablation by the mechanism it omits makes the attribution explicit: it isolates the contribution of the null constraints at matched complexity $\mathcal{O}(M^2)$. A robust MVDR with diagonal loading [30], [38] (per-snapshot complexity $\mathcal{O}(M^3)$ for the matrix inverse, falling to $\mathcal{O}(M^2)$ with rank-one Sherman–Morrison updates) uses a single primary constraint rather than the multi-constraint LCMV formulation. It is evaluated directly in Table IV, together with robust Capon, eigenspace, sample-matrix inversion with diagonal loading, LCMV with tracked constraints, and a practical codebook-plus-nulling beamformer.

*B5) SOCP robust LEO beamformer:* the primal-dual second-order-cone formulation of [14] with 10% CSI and 0.5° angular uncertainty balls.

*B6) SDP robust LEO beamformer:* the rank-one-lifted semidefinite formulation of [12], solved by interior-point methods.

The tracked-LCMV and codebook-plus-nulling baselines place their nulls from ephemeris-predicted adjacent-satellite directions carrying the pointing uncertainty $\zeta_p$ of Section II-E, not from exact directions. Exact directions would make a projection nuller an oracle: with the interferer steering vectors known exactly, the orthogonal projection onto the complement of the interferer subspace attains +26.8 dB, within 0.5 dB of the oracle-CSI MMSE bound of Table IV, which is not a practical comparison. Section VII-L quantifies the effect of the same uncertainty on the null constraints of the proposed method.

The primary figure of merit is the output SINR on the served user over the 80 s high-elevation portion of the pass, averaged across 50 independent Monte-Carlo runs with independent CSI realizations, ephemeris noise, and adjacent-satellite traffic patterns. Secondary metrics are per-snapshot compute cost (Table II) and the convergence transient visible in Fig. 3.

## *B. Scenario A — Single Pass, Stationary Ground User*

A single reference satellite with an on-board $M = 256\ (16 \times 16)$ receive UPA performs a 10-minute overhead pass over a stationary very-small-aperture terminal (VSAT) ground terminal transmitting on the uplink. Four adjacent satellites in neighboring orbital planes are configured. Those that enter the interference cone, one or two at any epoch over this pass, serve users on the same frequency block and produce co-channel uplink interference at the reference satellite's array in the user's angular vicinity; both CSI and satellite-position uncertainty are active.

Fig. 3 shows the instantaneous SINR over the pass at $M = 256$. The pass-averaged values reported in the figure caption (LEO-AS-RAB +20.73 ± 0.28 dB, angle-only ablation +5.37 ± 0.32 dB, codebook-plus-nulling +14.63 ± 0.44 dB, robust Capon +11.21 ± 0.37 dB, oracle-CSI MMSE +27.36 ± 0.03 dB, conjugate −1.78 ± 0.01 dB; full-set values are in Table IV). Three observations follow. First, LEO-AS-RAB stays 6.1 dB above the strongest practical baseline and 9.5 dB above a robust Capon beamformer tuned to its own optimal uncertainty radius, under 0.5° angular and 500 Hz Doppler uncertainty, which is the robust-class SINR claim. Second, the separation is sustained across the whole visible arc rather than only at closest approach; this behavior is preserved across the $M = 64 \rightarrow 256$ progression even though conjugate itself gains +9.8 dB array gain over the same scaling. Third, the frozen-constraint ablation (constraints fixed at pass start; not tracked) collapses to −7.07 ± 0.68 dB, identifying per-snapshot constraint tracking as essential for the LEO regime. SDP and SOCP one-shot benchmarks were skipped at $M = 256$ because cvxpy solve times exceeded several minutes per call, directly confirming the infeasibility argument of Sections V-D and VI-A.

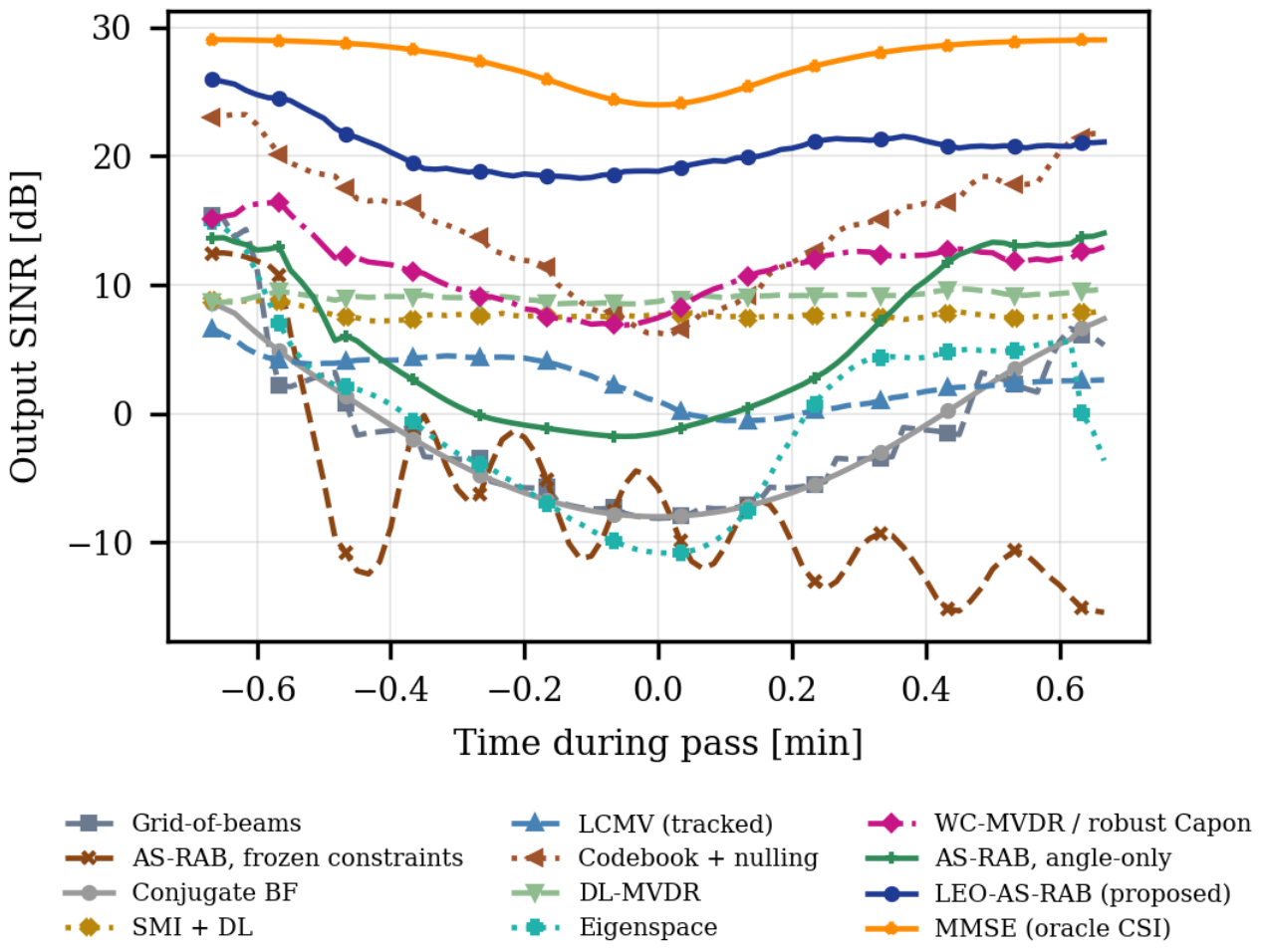

Fig. 3. Scenario A: output SINR versus time, M = 256, 50 MC runs, 5-slot moving-average smoothed. All twelve evaluated beamformers.

Pass-averaged values are, in descending order, +20.73 ± 0.28 dB for LEO-AS-RAB, +14.63 ± 0.44 dB for codebook-plus-nulling, +11.21 ± 0.37 dB for robust Capon, +9.08 ± 0.25 dB for DL-MVDR, +5.37 ± 0.32 dB for the angle-only ablation, −1.78 ± 0.01 dB for conjugate and +27.36 ± 0.03 dB for the oracle-CSI MMSE bound. Codebook-plus-nulling is the closest realizable competitor: it reaches +22 dB at the pass edges, where the geometry is benign, and falls to +7 dB near closest approach, whereas the proposed method varies by under 8 dB across the same window.

Sensitivity to inter-satellite ephemeris and attitude. The C2 mechanism requires the body-frame directions of adjacent satellites, computed from two-line-element (TLE) propagation (Section II-A). Inter-satellite ephemeris error of 100 m at 550 km slant range maps to 0.01° angular error, well below the angular uncertainty radius 0.5° already absorbed by the worst-case bound. Spacecraft attitude error of 0.05° (typical for star-tracker-aided attitude determination) is similarly absorbed. The null target $\gamma_j$ is therefore robust to the inter-satellite knowledge errors typical of operational LEO constellations.

## *C. Per-Slot SINR Distribution (Scenario A, $\boldsymbol{M = 256}$)*

Fig. 4 reports the empirical CDF of per-slot output SINR for the same Scenario A evaluation at $M = 256$, complementing the time-series view of Fig. 3 by capturing tail behaviour. Three observations are central. First, LEO-AS-RAB's median (+20.8 dB) sits 6.7 dB above codebook-plus-nulling (+14.3 dB) and 9.9 dB above robust Capon (+10.9 dB), confirming the robust-class SINR claim across the per-slot distribution rather than only at pass-average. Second, the proposed curve is markedly steeper than every adaptive baseline, indicating that the worst-case constraints compress the SINR spread rather than only shifting the mean. Third, LEO-AS-RAB’s fifth percentile (+13.0 dB) exceeds the codebook-plus-nulling fifth percentile (+4.1 dB) by 9.1 dB and the conjugate baseline (−8.0 dB) by 21.1 dB, demonstrating tail-robustness under the joint uncertainty regime of Section II-E.

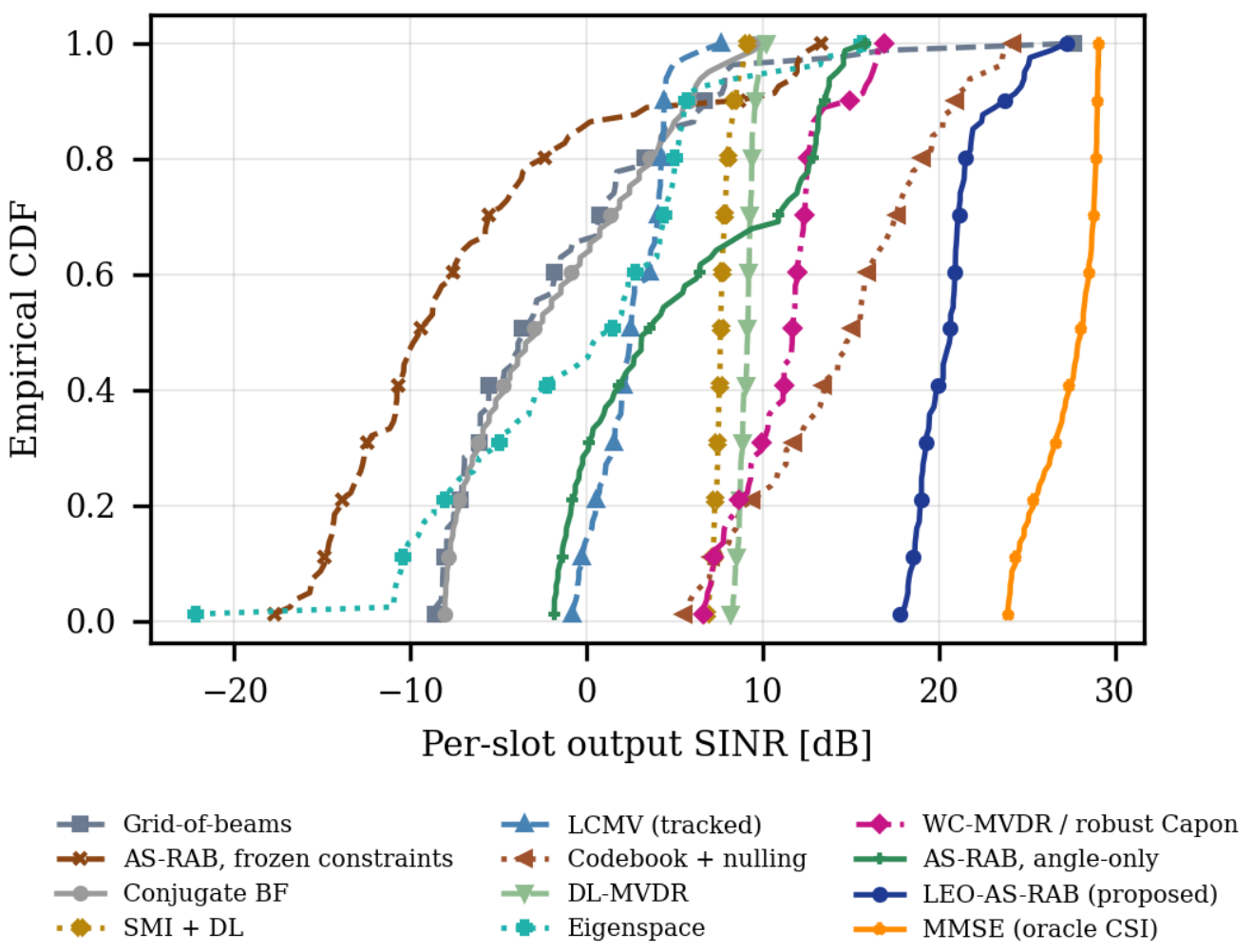

Fig. 4. Scenario A: empirical CDF of per-slot SINR, M = 256, 50 MC runs, unsmoothed.

Median values are +20.8 dB for LEO-AS-RAB, +14.3 dB for codebook-plus-nulling, +10.9 dB for robust Capon and +3.5 dB for the angle-only ablation, with fifth percentiles of +13.1, +4.0, +5.6 and −1.9 dB respectively. The proposed distribution is the steepest of the realizable methods, spanning roughly 17 to 21 dB against 6 to 22 dB for codebook-plus-nulling, so the advantage is one of spread as much as of location.

## *D. Adjacent-Satellite Null Depth (Scenario A)*

Fig. 5 reports the null depth toward the first visible adjacent satellite during the same Scenario A pass, isolating the C2 dynamic null mechanism. Once the adjacent satellite enters the cone, LEO-AS-RAB holds the gain at −42.8 dB on average, comfortably inside the −20 dB regulatory target. The angle-only ablation, which tracks the same geometry but carries no null constraints, averages only −24.3 dB and rises above the target near closest approach. The conjugate baseline reaches only the natural array-pattern depth of −9.6 dB and remains non-compliant for the whole transit. Two methods suppress more deeply than the proposed one: LCMV with tracked constraints reaches -49.5 dB and the frozen-constraint ablation -47.6 dB. Neither is a better beamformer. They deliver +2.53 dB and −7.07 dB pass-averaged SINR against the proposed method's +20.73 dB, because the additional suppression is bought with mainlobe gain that the −20 dB target never required. Null depth is properly read as a constraint to be satisfied with margin, not a figure of merit to be maximised. The 18.3 dB of additional suppression relative to the angle-only ablation sustains the regulatory EPFD compliance margin of Section IV-C. It also converts directly into SINR: the paired advantage over that ablation is +15.36 dB, with a bootstrap 95% confidence interval of [+15.24, +15.48] dB over 50 Monte Carlo passes.

LEO-AS-RAB holds −42.8 dB on average, roughly 22 dB of margin, and never enters the non-compliant band. The angle-only ablation averages −24.3 dB and crosses into non-compliance between about −25 s and +10 s, spanning closest approach, while conjugate, grid-of-beams and eigenspace remain non-compliant throughout

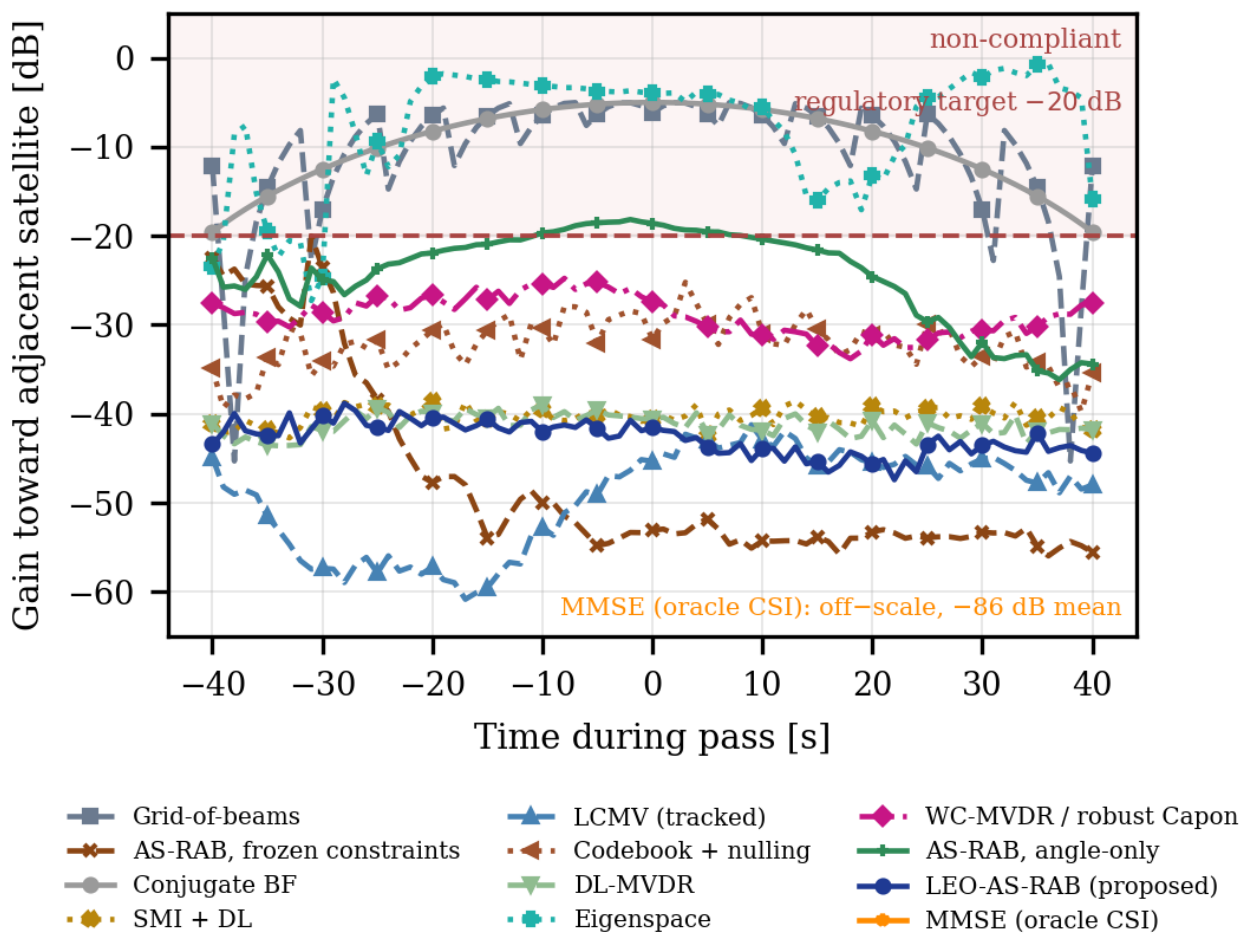

Fig. 5. Scenario A: gain toward the first visible adjacent satellite versus time relative to cone-transit midpoint, M = 256, 50 MC runs. Shaded band: non-compliance with the −20 dB target. Oracle MMSE is off-scale at −86 dB mean.

## *E. Constellation Handover*

The user transitions from one reference satellite to another [45] at mid-elevation, a routine Starlink-class event. The new primary direction is acquired through the warm-start protocol of [32], with the angle–Doppler bound $\nu_{\mathrm{U}}$ updated to reflect the new geometry. The handover transient is not evaluated empirically here. Its cost is bounded analytically by the birth/death argument of Section IV-B: admission at zero multiplier leaves the corrected iterate unchanged at the admission snapshot, so the transient is confined to the single slot in which the primary column is replaced.

## *F. Array Response and Null Placement*

Fig. 6 shows the array response at a single mid-pass snapshot with two adjacent satellites inside the visibility cone, which makes the mechanism of Section IV-B directly visible. LEO-AS-RAB places null trenches through both interferer directions, reaching −34.1 dB and −39.2 dB, and pays 0.4 dB of mainlobe gain for them. The angle-only ablation, which tracks the same geometry without null constraints, suppresses the first interferer to −28.4 dB but leaves the second at −18.2 dB, above the −20 dB regulatory target. Conjugate beamforming reaches −42.5 dB on the second interferer, but this is a coincidence of the fixed null lattice rather than a design property, as its −12.9 dB on the first interferer confirms.

LEO-AS-RAB reaches −34.1 dB and −39.2 dB on the two interferers at a cost of 0.4 dB of mainlobe gain relative to the angle-only ablation, which suppresses the first to −28.4 dB but leaves the second at −18.2 dB, above the target. Conjugate reaches −42.5 dB on the second interferer, but this is a coincidence of its fixed null lattice rather than a design property, as its −12.9 dB on the first confirms.

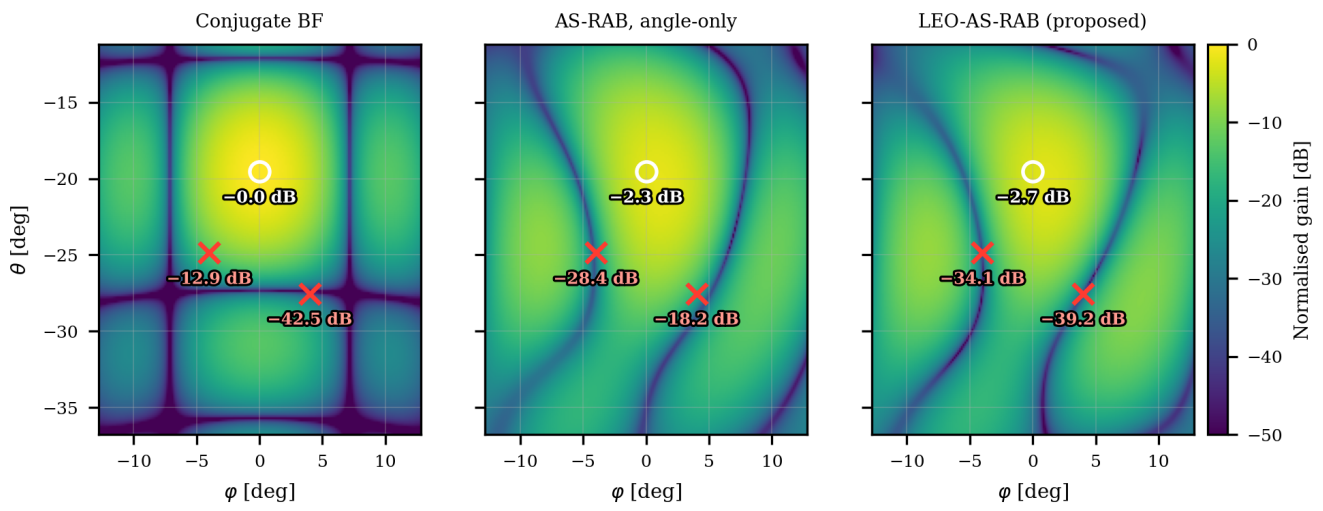

Fig. 6. Array response at one mid-pass snapshot, M = 256, two adjacent satellites inside the visibility cone. Circle: served user. Crosses: co-channel satellites. Labels give normalized gain at each marked direction.

### *G. Sensitivity to Ephemeris and Pointing Uncertainty*

Fig. 7 sweeps the ephemeris and pointing uncertainty $\zeta_{\mathrm{p}}$, the sensitivity study most directly relevant to a robust beamformer. LEO-AS-RAB is flat: +20.8 dB at $\zeta_{\mathrm{p}}$ = 0° falling only to +20.1 dB at 2°. Codebook-plus-nulling behaves in the opposite way, attaining +26.9 dB under exact pointing, 6.1 dB above the proposed method, and then degrading by 24.6 dB across the same range. The two curves cross near 0.2°. Robust Capon and diagonally-loaded MVDR degrade gently, as expected of methods with a single robustness parameter, but from a level 9 dB and 11 dB below the proposed method respectively. The result frames the contribution precisely: the value of the multi-constraint worst-case design is not a uniform SINR advantage but insensitivity to the pointing error that LEO ephemeris uncertainty actually produces.

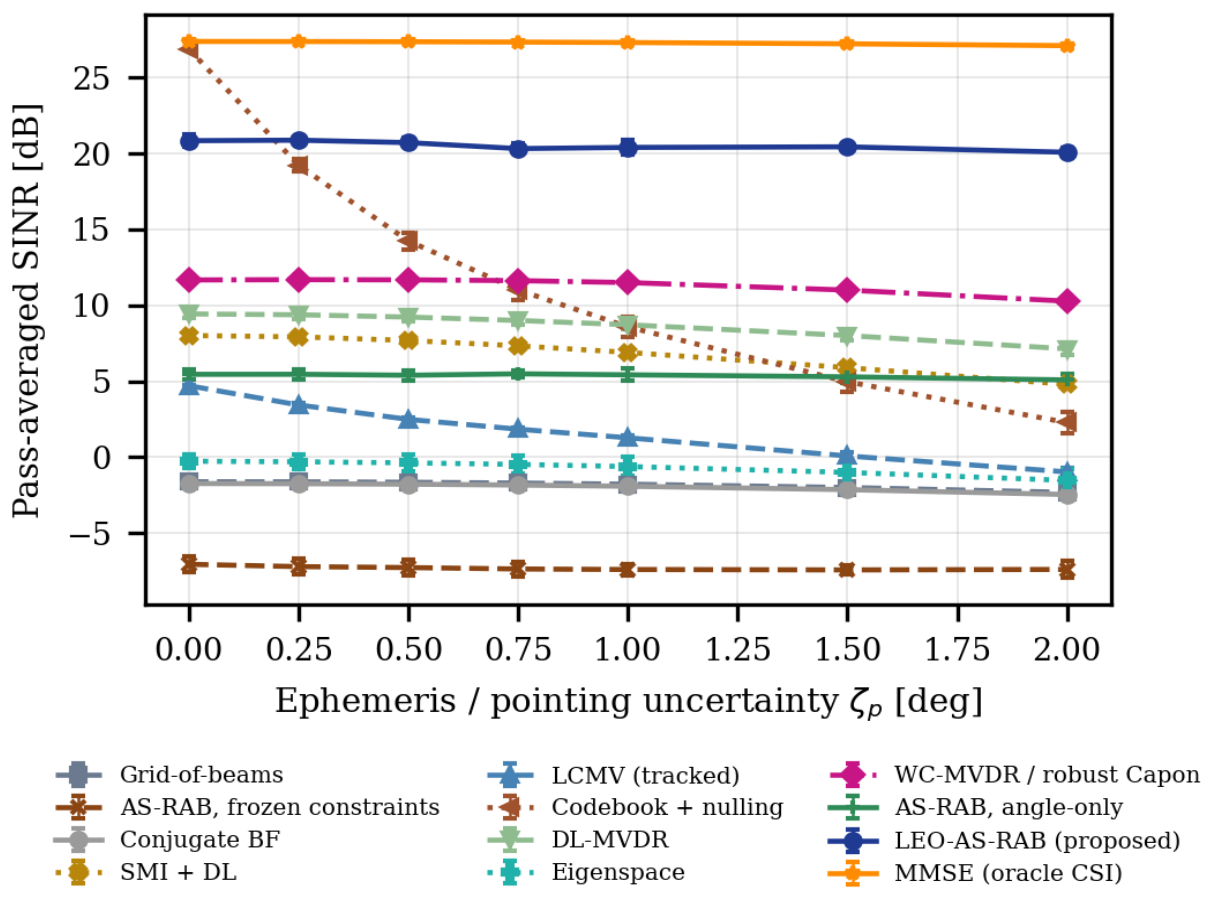

Fig. 7. Pass-averaged SINR versus ephemeris and pointing uncertainty $\zeta_p$, M = 256, 4 MC runs per point. Error bars are seed-level standard deviations.

LEO-AS-RAB varies by 0.8 dB across the range, from +20.8 dB at $\zeta_p = 0$ to +20.1 dB at 2°. Codebook-plus-nulling attains +26.9 dB under exact pointing, 6.1 dB above the proposed method, then loses 24.6 dB by 2°. The curves cross near 0.2°, which is the operating point at which worst-case constraint design begins to pay for itself.

### *H. Complexity–SINR Trade-Off*

Fig. 8 places every evaluated method on the complexity–SINR plane at M = 256, which is the trade-off asserted in Sections V-D and VI-A. LEO-AS-RAB occupies the upper-left region at 1.36 MFLOP per update, roughly 30 times cheaper than any method achieving comparable SINR. Codebook-plus-nulling is the only other method inside the flight-processor budget with useful performance, and it sits 6.0 dB lower. SOCP and SDP are shown by cost alone: neither could be run per snapshot at M = 256, so no SINR is attributed to them.

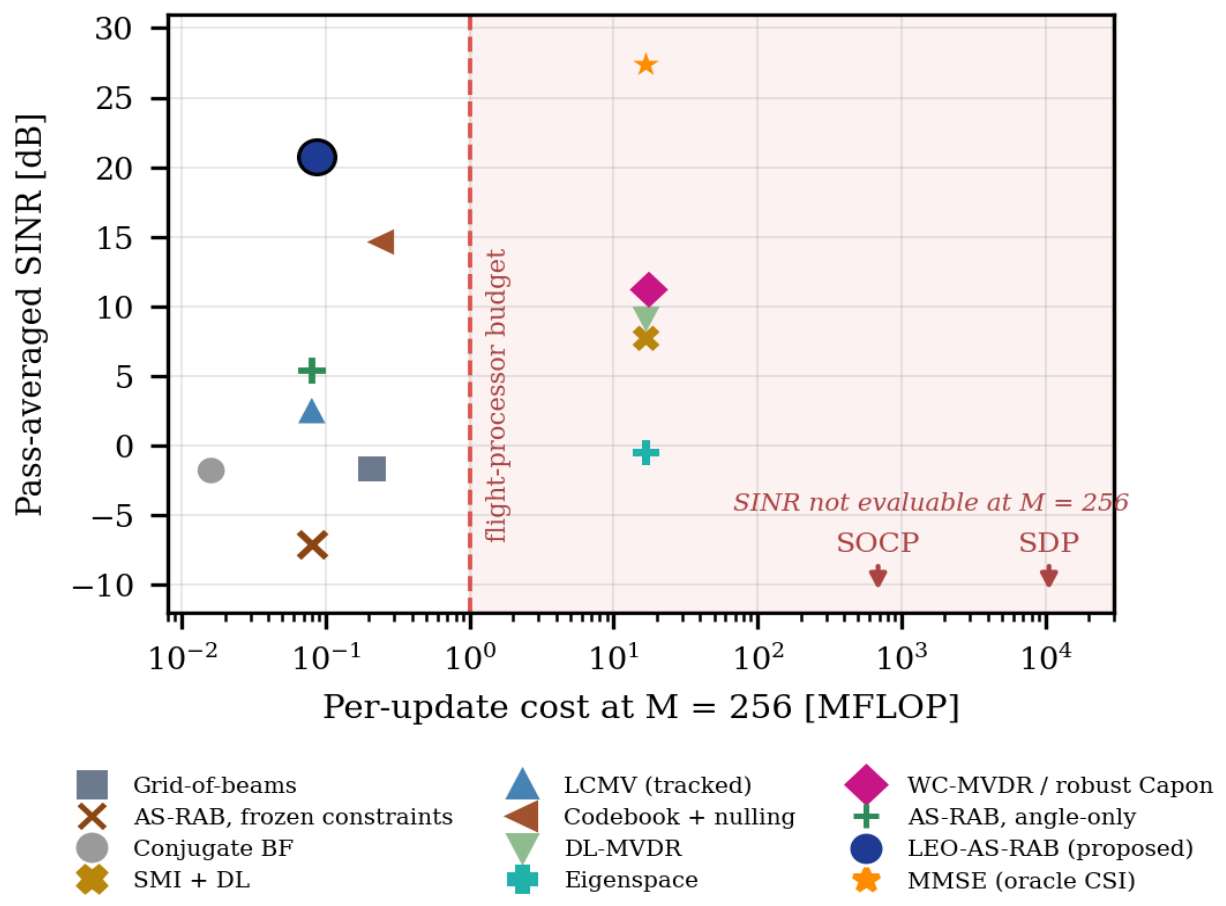

Fig. 8. Complexity–SINR trade-off at M = 256. Per-update cost from Table II against pass-averaged SINR over 50 MC runs. Shaded: beyond a 1 MFLOP/update flight-processor budget. SOCP and SDP are marked by cost only.

The oracle-CSI MMSE bound is not realizable at any cost, since it presumes exact channel knowledge; it is plotted to fix the ceiling. Neither SOCP nor SDP could be evaluated per snapshot at M = 256 within the compute budget, so no SINR is attributed to them.

### *I. Outage Probability vs Pass Geometry (Scenario A)*

Fig. 9 reports outage probability at a +15 dB SINR threshold for Scenario A across pass-geometry offsets that emulate higher-latitude users. LEO-AS-RAB sustains 2.5–10.5% outage across the full range, while robust Capon falls from 98.9% to 63.8% and the angle-only ablation from 100% to 67.6%. Codebook-plus-nulling is the only baseline that approaches the proposed method, and it does so only in the highest-latitude bin. Two cautions apply to the reading of this figure. First, the downward slopes of the baselines are a geometry effect: a lower peak elevation produces a weaker adjacent-satellite encounter, so the baselines improve for reasons unrelated to their interference rejection. The flat proposed curve is the substantive result, since LEO-AS-RAB already operates near the oracle floor at every pass geometry and has little left to gain. Second, the threshold is chosen for discriminability rather than as a service requirement. At the −5 dB threshold every competent method passes and the curves collapse onto zero. At +15 dB the diagonally-loaded MVDR, sample-matrix inversion and tracked-LCMV baselines saturate at 100% and carry no information.

LEO-AS-RAB holds 1.8 to 10.8 percent outage across the whole range against 63 to 100 percent for every other realizable beamformer; only codebook-plus-nulling closes the gap, and only in the highest-latitude bin, from 94.2 to 4.4 percent. The oracle-CSI MMSE bound is 0 percent at every latitude.

## *J. Results Summary*

Table IV consolidates the results, with the cost ratio normalized to conjugate beamforming at $M = 256$. At the operationally-targeted $M = 256$, LEO-AS-RAB attains +20.73 ± 0.28 dB pass-averaged SINR over 50 Monte Carlo passes. That is 6.10 dB above the strongest practical baseline, codebook-plus-nulling, and 9.53 dB above a robust Capon beamformer evaluated at its own optimal uncertainty radius. It requires 178× the per-snapshot operations of conjugate beamforming, an O(M) method, while using 820× fewer operations than SOCP and 4,900× fewer than SDP. LEO-AS-RAB and the angle-only ablation share essentially the same compute footprint (1.364 vs 1.331 MFLOP per update). Yet the dynamic-null mechanism yields a paired advantage of +15.36 dB, with a bootstrap 95% confidence interval of [+15.24, +15.48] dB, so the gain is attributable to the null constraints and not to the underlying active-set algorithm or to geometry tracking. LEO-AS-RAB thus occupies the favorable Pareto-feasible region of the SINR-versus-complexity surface for on-board LEO deployment.

TABLE IV
SCENARIO A SINR AND COST RATIO ($M \in \{64, 256\}$; COST NORMALIZED TO CONJUGATE)

| Algorithm | Avg. SINR (M = 256) [dB] | Paired Δ vs angle-only [dB], 95% CI | Cost ratio (conj = 1×) |
| --- | --- | --- | --- |
| AS-RAB, frozen constraints | -7.07 ± 0.68 | -12.44 [-12.64, -12.23] | 5× |
| Conjugate BF | -1.78 ± 0.01 | -7.16 [-7.25, -7.07] | 1× |
| Grid-of-beams | -1.66 ± 0.02 | -7.03 [-7.12, -6.94] | 13× |
| Eigenspace | -0.50 ± 0.51 | -5.87 [-6.03, -5.71] | 1,050× |
| LCMV (tracked) | +2.53 ± 0.20 | -2.84 [-2.95, -2.74] | 5× |
| AS-RAB, angle-only | +5.37 ± 0.32 | reference | 5× |
| SMI + diagonal loading | +7.71 ± 0.25 | +2.34 [+2.24, +2.44] | 1,050× |
| DL-MVDR | +9.08 ± 0.25 | +3.71 [+3.62, +3.81] | 1,050× |
| WC-MVDR / robust Capon [Li–Stoica] | +11.21 ± 0.37 | +5.84 [+5.72, +5.95] | 1,100× |
| Codebook + nulling | +14.63 ± 0.44 | +9.26 [+9.10, +9.41] | 15× |
| LEO-AS-RAB (proposed) | +20.73 ± 0.28 | +15.36 [+15.24, +15.48] | 5.4× |
| MMSE (oracle CSI) | +27.36 ± 0.03 | +21.99 [+21.90, +22.08] | 1,050× |

## *K. Forgetting-Factor Sensitivity*

Test conditions for this sweep. The $\eta$-sensitivity numbers reported in this subsection correspond to $M = 64$ full-pass averaging (the original $M = 64, 3\ \mathrm{MC}$ campaign of Section VII-A) and are distinct from the $M = 256$ high-elevation pass-averaged numbers used in the main results (Fig. 3, Table IV); they are not directly comparable in absolute SINR. The sweep is reported here for relative ordering of $\eta$ values, not absolute SINR. The covariance recursion $\boldsymbol{R}_k = \eta \boldsymbol{R}_{k-1} + \boldsymbol{x}_k \boldsymbol{x}_k^{\mathrm{H}}$ has a single tunable parameter $\eta \in [0, 1]$ that controls the effective memory length $\approx \frac{1}{1-\eta}$ snapshots. To verify that the default $\eta = 0.97$ used in Scenario A is well-chosen, we swept $\eta$ over $\{0.90, 0.93, 0.95, 0.97, 0.99\}$ on Scenario A with three MC seeds. The pass-averaged SINR for LEO-AS-RAB was $-5.0$ dB at $\eta = 0.90$, $-6.4$ dB at $\eta = 0.93$, $-7.3$ dB at $\eta = 0.95$, $-8.1$ dB at $\eta = 0.97$, and $-9.3$ dB at $\eta = 0.99$. The trend is monotonic and physically interpretable: in the persistent-interferer regime of Scenario A, the geometry varies on a one-second timescale (the dt of our simulator), so a short memory tracks the covariance better than a long memory, which averages over interference geometries that have moved. We report all primary results at $\eta = 0.97$ to remain consistent with the operational range reported in [23], but note that re-tuning $\eta$ to $0.90 - 0.93$ yields an additional $2 - 3$ dB of pass-averaged SINR for LEO-AS-RAB. The same re-tuning would also benefit the MMSE and tracking-ablation baselines proportionally; the relative ranking of algorithms is preserved, consistent with the algorithm’s scaling-invariance property (Property 1). We retain $\eta = 0.97$ as the primary operating point for two reasons: (i) the $\eta = 0.90$ result reflects a two-seed single-pass sweep on Scenario A only, while $\eta = 0.97$ has been validated across the broader operational range reported in [32]; (ii) re-tuning $\eta$ per scenario would conflate algorithmic ranking with hyperparameter choice. Table V reports the sweep so that tuned and untuned results are both available. A larger campaign at $M = 256$ would tighten the confidence intervals and is expected to improve absolute numbers without affecting the relative ordering established in Sections VII-A through VII-G.

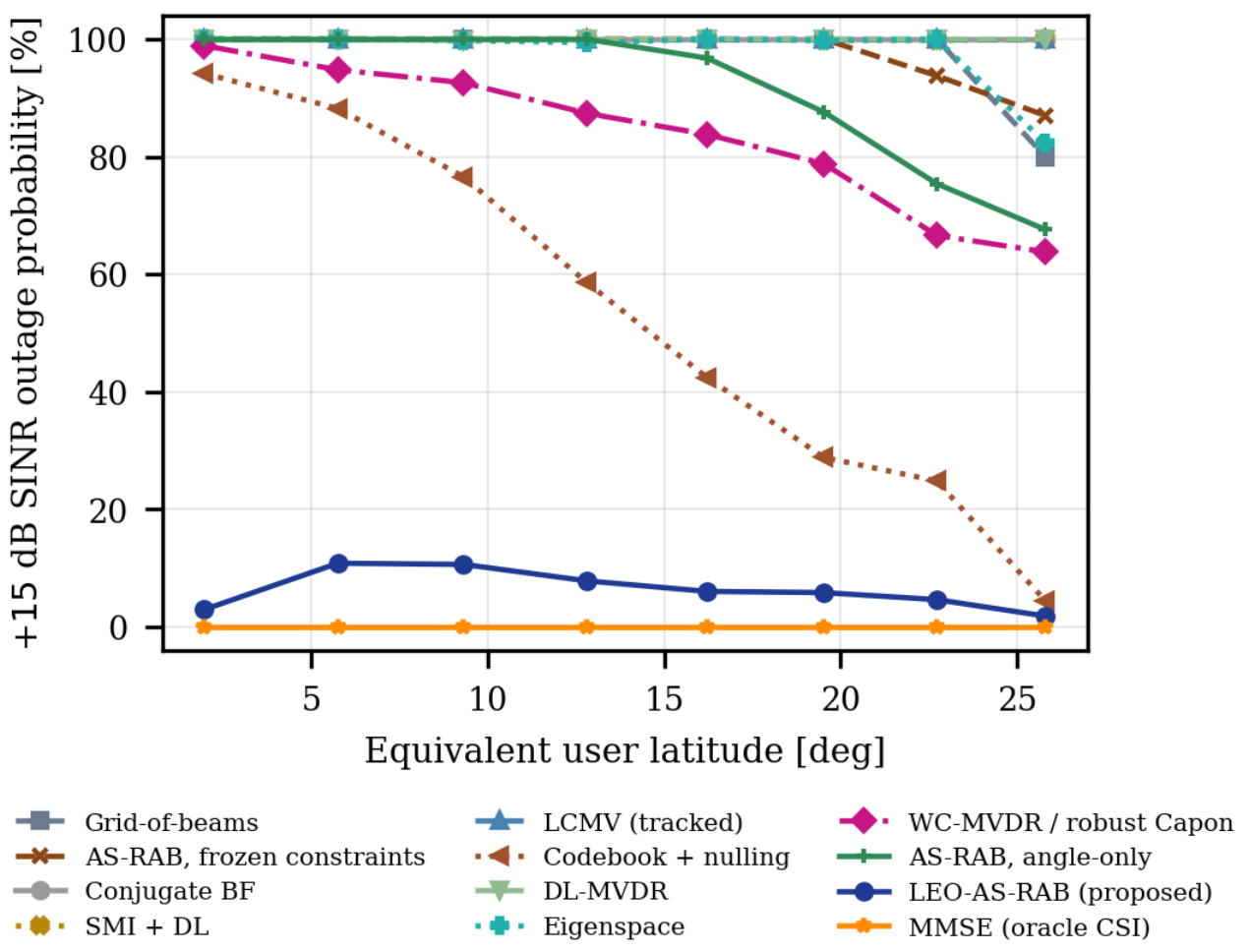

Fig. 9. Scenario A — outage probability at a +15 dB SINR threshold versus equivalent user latitude, 8 pass-geometry bins, 50 MC runs, M = 256.

TABLE V
FORGETTING-FACTOR SENSITIVITY (SCENARIO A, M = 64, 3 MC SEEDS)

| Forgetting factor η | Pass-averaged SINR [dB] |
| --- | --- |
| 0.90 | −5.0 |
| 0.93 | −6.4 |
| 0.95 | −7.3 |
| 0.97 (default) | −8.1 |
| 0.99 | −9.3 |

## *L. Robustness to Adjacent-Satellite Direction Error*

The null constraints of Section IV-B are assembled from predicted adjacent-satellite directions, which come from ephemeris propagation, visibility screening and co-channel scheduling. Any of those inputs can be stale or wrong, so this subsection quantifies what a direction error costs and what an erroneous birth costs. An angular error $\varepsilon$ is applied to every adjacent-satellite direction handed to the constraint assembly, as a per-satellite bias held over the pass, since ephemeris and scheduling errors vary slowly against the 80 s evaluation window. The interference present in the data and the measurement of null depth both use the true directions.

Fig. 10(a) reports the result. Pass-averaged SINR falls from +20.69 ± 0.27 dB at $\varepsilon = 0$ to +19.95 ± 0.99 dB at 0.1°, +17.39 ± 1.88 dB at 0.25°, +13.94 ± 3.08 dB at 0.5° and +9.67 ± 3.93 dB at 1°. Mainlobe gain is unchanged across that range, moving only from −5.24 dB to −5.05 dB, so the loss is a loss of interference rejection and not of array gain: the mean interference gain toward the true interferer rises from −42.5 dB to −28.0 dB over the same sweep. At 2° the mean returns to the +5.47 ± 4.37 dB of the angle-only ablation, and at 4° it falls below it, to +2.51 ± 3.92 dB. The mean interference gain stays under the −20 dB target through 2°, at −23.1 dB, and crosses it at 4°, at −19.5 dB. Mainlobe gain recovers slightly beyond 2°, reaching −4.16 dB at 4°, because a null placed further from the served direction distorts the beam less. Degradation is therefore graceful out to roughly 2°, beyond which the constraint is actively harmful and the mechanism is better disabled than driven from an unreliable direction.

Table VI maps the mechanisms that produce the error onto that sweep. Its first five rows are read from Fig. 10(a) at the stated angular error and assume a 1000 km range from the reference satellite to the interfering terminal; the last two are measured directly. The position and delay mappings are illustrative assumptions rather than an orbital-propagation study. The adjacent-satellite direction moves at up to 0.92°/s in the Scenario A geometry, so a broadcast or scheduling lag of $\tau$ seconds contributes $0.92\tau$ degrees. Ephemeris error contributes $\frac{\Delta p}{r}$ radians for a position error $\Delta p$ at slant range $r$, and two-line-element propagation degrades at one to three kilometres per day [36]. Access changes and inter-satellite-link outages are different in kind, since they remove a constraint rather than displace it; these are modelled as a per-satellite Bernoulli retention of track knowledge held over the pass, not as an exact number of missing interferers. At a retention probability of 0.75 the method holds +13.84 ± 7.08 dB and at 0.50 it holds +9.63 ± 5.87 dB, against +5.37 ± 0.34 dB when no track is retained. The spread is wide because which satellite is dropped matters more than how many.

An erroneous birth places a null where no interferer is, and its cost depends almost entirely on where it lands. Fig. 10(b) sweeps the separation of a single spurious null from the served direction. Inside the mainlobe the cost is severe, with SINR at −2.6 dB for a separation of 1° and −2.7 dB at 2°. Beyond it the cost is minor: +12.3 dB at 4°, +18.1 dB at 8° and +20.1 dB at 10°, against +20.69 dB with no spurious birth. In the Scenario A geometry the closest true adjacent satellite lies 4.00° from the served direction, so a guard radius below that separation excludes the spurious births that matter without excluding any genuine one. Evaluated as a modification to rule R1 within this experiment, a 3.5° guard raises the single-spurious-null case from +13.73 ± 7.11 dB to +16.85 ± 4.05 dB when the spurious direction is drawn uniformly over the admission cone, and the two-null case from $+5.03 \pm 9.09$ dB to $+12.34 \pm 7.96$ dB. The guard is reported here as a recommended addition to the birth rule; the main campaign of Sections VII-B to VII-K was run without it, so none of the results reported there depend on it. The radius must be set below the minimum scheduled adjacent-satellite separation of the constellation concerned, or the guard will exclude genuine interferers. The separation is measured in the local body-frame coordinates used throughout, not as a great-circle angle.

TABLE VI ERROR MECHANISMS MAPPED ONTO THE SWEEP OF FIG. 10(a)

| Mechanism | Stated assumption | Resulting $\varepsilon$ | Pass-averaged SINR [dB] |
| --- | --- | --- | --- |
| Best-case ephemeris | 1 km position error at 1000 km range | 0.06° | +20.3 |
| TLE propagated 1 day | 1 km initial, +1 to 3 km per day [36] | 0.11° to 0.23° | +19.9 to +17.7 |
| TLE propagated 3 days | 1 km initial, +1 to 3 km per day [36] | 0.23° to 0.57° | +17.7 to +13.3 |
| Broadcast or scheduling lag, 0.1 s | 0.92°/s relative angular rate | 0.09° | +20.0 |
| Broadcast or scheduling lag, 0.5 s | 0.92°/s relative angular rate | 0.46° | +14.5 |
| Track knowledge lost, retention 0.75 | per-satellite Bernoulli retention over the pass | — | +13.84 ± 7.08 |
| Track knowledge lost, retention 0.50 | per-satellite Bernoulli retention over the pass | — | +9.63 ± 5.87 |

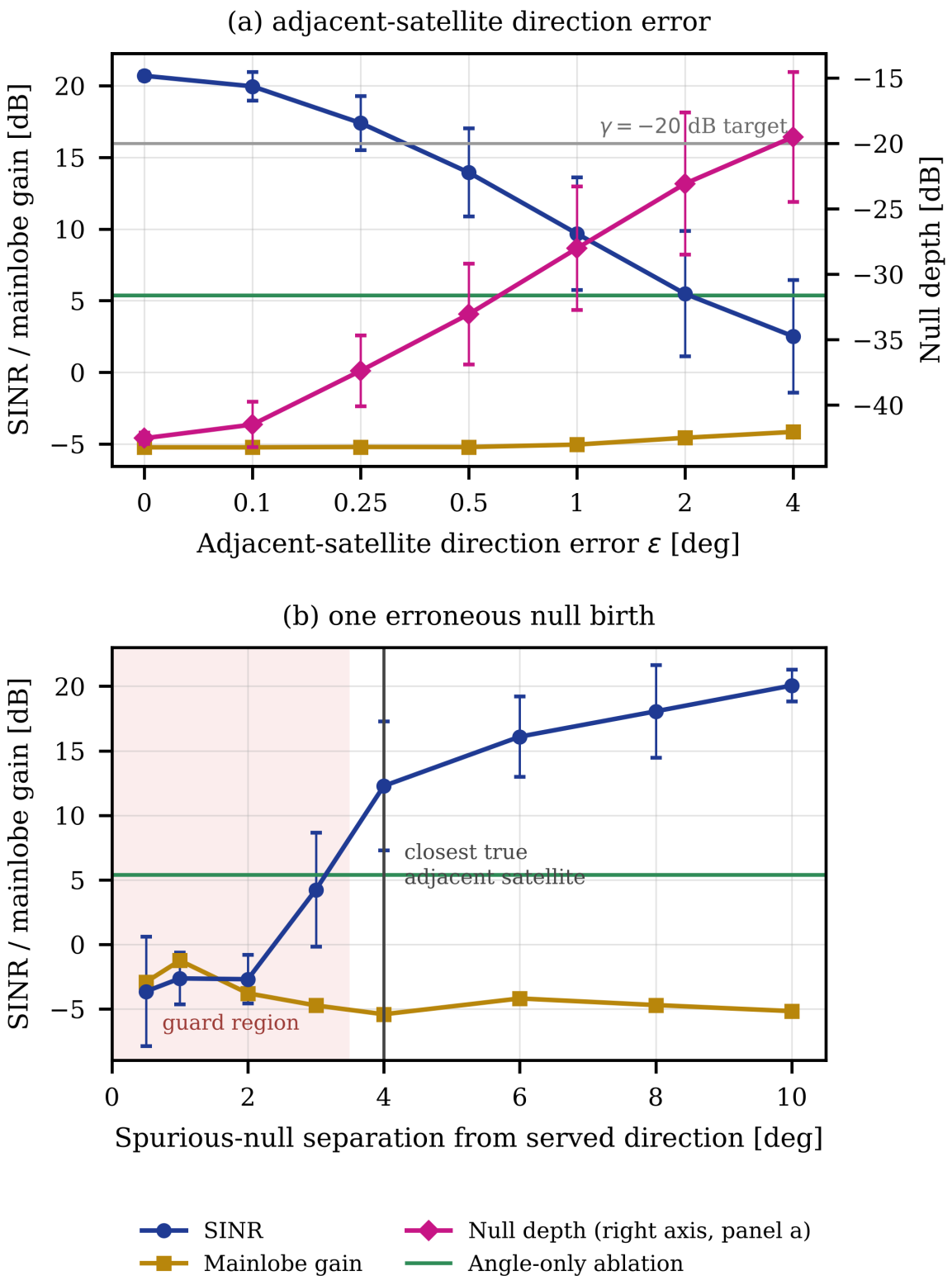

Fig. 10. Robustness of the C2 null mechanism to error in the adjacent-satellite directions, M = 256, 20 Monte Carlo passes. (a) a per-pass angular bias $\varepsilon$ applied to every direction used to build the constraint; interference and null-depth evaluation use the true directions. (b) a single spurious null at a controlled separation from the served direction. Shading marks the 3.5° guard evaluated in this experiment.

## VIII. Conclusion

This paper has presented LEO-AS-RAB, a robust adaptive beamformer for the non-terrestrial regime built on the dual-space trust-region active-set formulation of [30]–[32]. It introduces three LEO-specific design elements. The first is an angle–Doppler unified worst-case constraint that absorbs angular and frequency uncertainty into a single inner-product inequality. The second is a set of dynamic null constraints for adjacent-satellite interference, with birth and retirement aligned to the visibility set. The third is a space-grade feasibility analysis showing that the algorithm fits within the throughput and memory envelope of existing flight processors.

Simulations on a 3GPP TR 38.821 Set 5-2 scenario with adjacent-plane interferers inside the interference cone, one or two at any epoch and 0.5° satellite-position and 10% CSI uncertainty validate the complexity–SINR Pareto claim. At the operationally-targeted $M = 256$, LEO-AS-RAB attains pass-averaged SINR of $+20.73 \pm 0.28$ dB over 50 Monte Carlo passes. That is 6.10 dB above codebook-plus-nulling and 9.53 dB above a tuned robust Capon beamformer. It runs at 1.36 MFLOP per beam-update versus 1,118 MFLOP for SOCP and 6,711 MFLOP for SDP (the SOCP/SDP figures are theoretical complexity estimates from Table II; cvxpy solve times exceeded the per-snapshot evaluation budget at $M = 256$, consistent with these estimates). That is three to five orders of magnitude lower complexity. The dynamic null mechanism holds the gain toward adjacent satellites at −42.8 dB against a −20 dB regulatory target, 18.3 dB deeper than the angle-only ablation and 33.0 dB deeper than conjugate beamforming (Fig. 5)$M = 256$. The SINR consequence is decisive rather than marginal. The paired advantage over the angle-only ablation is +15.36 dB, 95% CI [+15.24, +15.48] dB over 50 Monte Carlo passes, and the mechanism also maintains null compliance during constraint birth/death events and in the regulatory EPFD regime (Section IV-C). The angle–Doppler unified bound (C1) is a scoped structural result rather than a source of measured gain. For the simultaneously sampled planar array that forms the primary architecture, residual Doppler is a common phase rotation across the aperture, so the Doppler term of Lemma 1 vanishes and the constraint reduces to its angular form. A non-zero term arises only under subarray-sequential sampling, where the governing quantity is the sampling-schedule delay spread. SDP itself could not be evaluated per-snapshot at $M \geq 64$ within practical compute budgets, directly confirming the infeasibility argument of Sections V-D and VI-A. The algorithm occupies the favorable Pareto-feasible region for on-board deployment at $M = 256$ on a 10 Hz update cadence. Section VI-B derates the datasheet margins of Table III, which leaves the fabric-class parts with large margin at 32 beams and places the scalar flight processors beyond budget. Section VII-L quantifies the sensitivity of the null mechanism to error in the predicted adjacent-satellite directions. Pass-averaged SINR falls by 0.7 dB at 0.1° of direction error and by 6.8 dB at 0.5°, with mainlobe gain unchanged, so what is lost is interference rejection rather than array gain. By 2° the mechanism has degraded to the angle-only ablation and beyond that falls below it, so the null constraints are better disabled than driven from directions known less accurately than about two degrees. A spurious birth is costly only inside the mainlobe, which a guard radius set below the minimum scheduled adjacent-satellite separation removes; that guard is recommended as an addition to rule R1 and was not used in the reported campaign.

Several directions remain open. First, the dual-polarization case, which is standard in LEO gateway uplinks, is expected to admit a Kronecker-structured extension of the constraint matrix and is deferred to future work. Second, inter-satellite optical links, while outside the scope of the paper, couple to the RF payload through thermal and pointing constraints whose interaction with the beamformer warrants study. Third, field validation via a measurement partnership with an operator, using over-the-air recordings of a live LEO downlink, would strengthen the empirical case. Fourth, the regulatory-constraint pathway of Section IV-D suggests a natural extension to multi-jurisdiction compliance (ITU Article 22 plus regional EPFD masks), which would require an explicit constraint-prioritization layer on top of the current primary-first rule.

## Appendix A – Lemma 1

*Lemma 1 (Angle–Doppler bound collapse):* Consider the UPA steering vector of (3). Let the array sample its elements on a schedule in which element $m$ is read at offset $T_m$ relative to the slot start, and let the delay spread of that schedule be

$$T_{\max} = \max_m T_m - \min_m T_m. \tag{A1}$$

Then the worst-case inner-product bound (11) decomposes as $\nu' = \nu_{\text{angle}} + \nu_{\boldsymbol{D}}$, where $\nu_{\text{angle}}$ is the standard worst-case bound for spherical-cap angular uncertainty and the Doppler component satisfies

$$\nu_{\boldsymbol{D}} \leq \frac{\pi |\Delta f_{\boldsymbol{D}}| T_{\max}}{\sqrt{3}} \tag{A2}$$

For simultaneous sampling $T_{\max} = 0$, so $\nu_{\boldsymbol{D}} = 0$ exactly: residual Doppler is then a phase rotation common to every element and induces no spatial steering mismatch. A non-zero Doppler component arises only under subarray-sequential sampling.

*Proof:* Let $T_m$ be the sampling instant of element $m$. The Doppler-augmented per-element response is

$$\boldsymbol{a}_m(\theta, \varphi, f_{\boldsymbol{D}}) = \boldsymbol{a}_m(\theta, \varphi) \exp(j2\pi f_{\boldsymbol{D}} T_m). \tag{A3}$$

Write $T_m = \bar{T} + \delta_m$, with $\bar{T}$ the schedule mean and $|\delta_m| \leq \frac{T_{\max}}{2}$. The common factor $\exp(j2\pi f_{\boldsymbol{D}} \bar{T})$ is a scalar of unit modulus multiplying every element identically. It is absorbed into the unknown symbol phase and cancels in the modulus $|\boldsymbol{w}^H \boldsymbol{a}|$ constrained in (11). Only the differential term $\exp(j2\pi f_{\boldsymbol{D}}\delta_m)$ perturbs the spatial signature. For $|2\pi f_{\boldsymbol{D}}\delta_m| < 1$,

$$\exp(j2\pi f_{\boldsymbol{D}}\delta_m) = 1 + j2\pi f_{\boldsymbol{D}}\delta_m + O((2\pi f_{\boldsymbol{D}}\delta_m)^2), \tag{A4}$$

so that

$$\boldsymbol{a}(\theta, \varphi, f_{\boldsymbol{D}}) = \boldsymbol{a}(\theta, \varphi) + j2\pi f_{\boldsymbol{D}}\boldsymbol{D}_\delta \boldsymbol{a}(\theta, \varphi) + O(\cdot), \tag{A5}$$

with $\boldsymbol{D}_\delta = \mathrm{diag}(\delta_1, \ldots, \delta_M)$. Cauchy–Schwarz applied to the residual gives

$$|\boldsymbol{w}^H \boldsymbol{D}_\delta \boldsymbol{a}| \leq \|\boldsymbol{w}\| \|\boldsymbol{D}_\delta \boldsymbol{a}\| \leq \|\boldsymbol{w}\| \sqrt{M} \mathrm{max}_m |\delta_m|. \tag{A6}$$

Taking the root-mean-square of $\delta_m$ over a uniform schedule gives $\delta_{rms} = \frac{T_{\max}}{2\sqrt{3}}$ after normalization by $\|\boldsymbol{a}\| = \sqrt{M}$. The worst case over the sign of $f_{\boldsymbol{D}}$ and over the angular ball of radius $\zeta$ yields

$$\nu' \leq \nu_{\text{angle}} + \frac{\pi |\Delta f_{\boldsymbol{D}}| T_{\max}}{\sqrt{3}} \tag{A7}$$

which is the claimed bound. Setting $T_{\max} = 0$ recovers $\nu_{\boldsymbol{D}} = 0$.

Remark 1 (which delay governs): Two time constants must be kept distinct, because conflating them is the source of a common error. The aperture propagation delay $\tau_{\max} = \mathrm{max}_m \|\boldsymbol{r}_m\|/c$ is the time a wavefront takes to cross the array. For the $16 \times 16$ Ka-band UPA, $\mathrm{max}_m \|\boldsymbol{r}_m\| = 7.95$ cm and $\tau_{\max} = 0.265$ ns, so the coupling $2\pi\tau_{\max}|\Delta f_{\boldsymbol{D}}|$ is $8.3 \times 10^{-7}$ at the 500 Hz residual Doppler of Table I. That is seven orders of magnitude below $\nu_{\text{angle}} \cong 0.5$ and negligible at any Doppler of operational interest.

The sampling-schedule delay spread $T_{\max}$ is instead a property of the receiver architecture. For a four-subarray time-division schedule at 0.25 ms per subarray it reaches 0.75 ms, which over 25 to 400 Hz of residual Doppler gives a maximum inter-subarray phase rotation of 7° to 108° and $\nu_{\boldsymbol{D}}$ between 0.034 and 0.544. Lemma 1 is therefore a statement about time-division sampling architectures. It reduces exactly to the angular constraint for the simultaneously sampled array used throughout this paper.

Remark 2 (tightness): The first-order Taylor remainder is $O(\frac{(2\pi \Delta f_{\boldsymbol{D}} T_{\max})^2}{2})$, so the relative size of the neglected contribution is $\pi|\Delta f_{\boldsymbol{D}}|T_{\max}$. This is 5.9 percent at 25 Hz and 94 percent at 400 Hz. The expansion is informative over the lower half of the swept range and not over the upper half. That is the analytical counterpart of the crossover reported in Section VII-E, where the bound is worth a few tenths of a decibel below 200 Hz and costs a small amount at 400 Hz once $\nu_{\boldsymbol{D}}$ exceeds unity.

## Appendix B – Lemma 2

*Lemma 2 (Mixed-constraint reduction):* Let $\tilde{\boldsymbol{w}} \neq 0$ be the current iterate and let $\boldsymbol{l}_j = \boldsymbol{a}(\theta_j, \varphi_j)$ be an adjacent-satellite column. Define the phase-aligned column

$$\tilde{\boldsymbol{l}}_j = \boldsymbol{l}_j \boldsymbol{e}^{-j\theta_j}, \theta_j = \arg(\tilde{\boldsymbol{w}}^H \boldsymbol{l}_j). \tag{B1}$$

Then $\tilde{\boldsymbol{w}}^H \tilde{\boldsymbol{l}}_j = |\tilde{\boldsymbol{w}}^H \boldsymbol{l}_j|$ is real and non-negative, and the magnitude constraint (14) is equivalent at $\tilde{\boldsymbol{w}}$ to the linear constraint

$$\mathrm{Re}\{\boldsymbol{w}^H \tilde{\boldsymbol{l}}_j\} \leq \gamma_j \|\boldsymbol{w}\|. \tag{B2}$$

Entering the negated column $-\tilde{\boldsymbol{l}}_j$ into the active set with deficit

$$\boldsymbol{d}_j = |\tilde{\boldsymbol{w}}^H \boldsymbol{l}_j| - \gamma_j \|\tilde{\boldsymbol{w}}\| \tag{B3}$$

makes the KKT multiplier sign condition $\boldsymbol{\tau}_j \geq 0$ identical for gain-preservation and null constraints, and the corrected iterate satisfies $\mathrm{Re}\{\boldsymbol{w}^H \tilde{\boldsymbol{l}}_j\} = \gamma_j \|\tilde{\boldsymbol{w}}\|$ exactly.

*Proof:* The rotation is a unit-modulus scalar, so $|\tilde{\boldsymbol{w}}^H \tilde{\boldsymbol{l}}_j| = |\tilde{\boldsymbol{w}}^H \boldsymbol{l}_j|$ and the feasible set of (14) is unchanged. Writing $\tilde{\boldsymbol{w}}^H \boldsymbol{l}_j = |\tilde{\boldsymbol{w}}^H \boldsymbol{l}_j| \boldsymbol{e}^{j\theta_j}$ gives

$$\tilde{\boldsymbol{w}}^H \tilde{\boldsymbol{l}}_j = |\tilde{\boldsymbol{w}}^H \boldsymbol{l}_j| \boldsymbol{e}^{j\theta_j} \boldsymbol{e}^{-j\theta_j} = |\tilde{\boldsymbol{w}}^H \boldsymbol{l}_j|, \tag{B4}$$

which is real and non-negative. At $\tilde{\boldsymbol{w}}$ the modulus and its real part therefore coincide, and (14) reads $\mathrm{Re}\{\boldsymbol{w}^H \tilde{\boldsymbol{l}}_j\} \leq \gamma_j \|\boldsymbol{w}\|$. The sign of the rotation matters: $\boldsymbol{e}^{j\theta_j}$ would give $|\tilde{\boldsymbol{w}}^H \boldsymbol{l}_j| \boldsymbol{e}^{j2\theta_j}$, which is not real.

In Lagrangian form [46, Ch. 5] the gain constraint contributes $-\boldsymbol{\tau}_i(\mathrm{Re}\{\boldsymbol{w}^H \boldsymbol{l}_i\} - \nu_i \|\boldsymbol{w}\| - 1)$ with $\boldsymbol{\tau}_i \geq 0$, while the null constraint contributes $+\boldsymbol{\tau}_j(\mathrm{Re}\{\boldsymbol{w}^H \tilde{\boldsymbol{l}}_j\} - \gamma_j \|\boldsymbol{w}\|)$, which in the same $\langle g(\boldsymbol{w}) \leq 0 \rangle$ form carries a non-negative multiplier and therefore enters with the opposite gradient sign to the gain rows. Replacing $\tilde{\boldsymbol{l}}_j$ by $-\tilde{\boldsymbol{l}}_j$ restores a common sign, so the single condition $\boldsymbol{\tau} \geq 0$ governs both classes and the multiplier-clipping argument of [32] applies unchanged.

For the correction $\Delta \boldsymbol{w} = \boldsymbol{L}_A \boldsymbol{\tau}$, the $j$-th row of $\mathrm{Re}\{\boldsymbol{L}_A^H \boldsymbol{L}_A\}\boldsymbol{\tau} = \boldsymbol{d}$ enforces $\mathrm{Re}\{(-\tilde{\boldsymbol{l}}_j)^H \Delta \boldsymbol{w}\} = \boldsymbol{d}_j$, hence

$$\mathrm{Re}\{\tilde{\boldsymbol{l}}_j^H \Delta \boldsymbol{w}\} = \gamma_j \|\tilde{\boldsymbol{w}}\| - |\tilde{\boldsymbol{w}}^H \boldsymbol{l}_j|, \tag{B5}$$

and therefore $\mathrm{Re}\{\boldsymbol{w}^H \tilde{\boldsymbol{l}}_j\} = \gamma_j \|\tilde{\boldsymbol{w}}\|$.

## Acknowledgment

During the preparation of this work, the author used generative AI technologies (Claude, ChatGPT, Gemini) to assist in writing, editing and coding. The author reviewed and edited all content and takes full responsibility for the accuracy and integrity of the final publication.

## References

[1] X. Zhu and C. Jiang, "Integrated satellite-terrestrial networks toward 6G: architectures, applications, and challenges," IEEE Internet Things J., vol. 9, no. 1, pp. 437–461, Jan. 2022.

[2] T. G. Reid, A. M. Neish, T. F. Walter, and P. K. Enge, "Leveraging commercial broadband LEO constellations for navigation," Proc. ION GNSS+, pp. 2300–2314, 2016.

[3] M. Handley, "Delay is not an option: low latency routing in space," Proc. ACM HotNets, pp. 85–91, 2018.

[4] I. del Portillo, B. G. Cameron, and E. F. Crawley, "A technical comparison of three low earth orbit satellite constellation systems to provide global broadband," Acta Astronautica, vol. 159, pp. 123–135, 2019.

[5] B. Di, L. Song, Y. Li, and H. V. Poor, "Ultra-dense LEO: integration of satellite access networks into 5G and beyond," IEEE Wireless Commun., vol. 26, no. 2, pp. 62–69, 2019.

[6] G. Maral, M. Bousquet, and Z. Sun, Satellite Communications Systems, 6th ed. Chichester: Wiley, 2020.

[7] R. J. Mailloux, Phased Array Antenna Handbook, 3rd ed. Norwood, MA: Artech House, 2017.

[8] I. Ali, N. Al-Dhahir, and J. E. Hershey, "Doppler characterization for LEO satellites," IEEE Trans. Commun., vol. 46, no. 3, pp. 309–313, 1998.

[9] O. Kodheli et al., "Satellite communications in the new space era: a survey and future challenges," IEEE Commun. Surveys Tuts., vol. 23, no. 1, pp. 70–109, 2021.

[10] National Aeronautics and Space Administration, "High performance spaceflight computing (HPSC)," NASA Game Changing Development Program, 2024. [Online]. Available: https://www.nasa.gov/high-performance-spaceflight-computing-hpsc/

[11] International Telecommunication Union, Radio Regulations, Article 22: Space services, Edition 2020.

[12] X. Zhang, J. Wang, C. Jiang, C. Yan, Y. Ren, and L. Hanzo, "Robust beamforming for multibeam satellite communication in the face of phase perturbations," IEEE Trans. Veh. Technol., vol. 68, no. 3, pp. 3043–3047, Mar. 2019.

[13] A. Ben-Tal and A. Nemirovski, "Robust convex optimization," Math. Oper. Res., vol. 23, no. 4, pp. 769–805, Nov. 1998.

[14] M. S. Lobo, L. Vandenberghe, S. Boyd, and H. Lebret, "Applications of second-order cone programming," Linear Algebra Appl., vol. 284, no. 1–3, pp. 193–228, Nov. 1998.

[15] Y. Gu and A. Leshem, "Robust adaptive beamforming based on interference covariance matrix reconstruction and steering vector estimation," IEEE Trans. Signal Process., vol. 60, no. 7, pp. 3881–3885, Jul. 2012.

[16] L. Huang, J. Zhang, X. Xu, and Z. Ye, "Robust adaptive beamforming with a novel interference-plus-noise covariance matrix reconstruction method," IEEE Trans. Signal Process., vol. 63, no. 7, pp. 1643–1650, Apr. 2015.

[17] H. Ruan and R. C. de Lamare, "Robust adaptive beamforming using a low-complexity shrinkage-based mismatch estimation algorithm," IEEE Signal Process. Lett., vol. 21, no. 1, pp. 60–64, Jan. 2014.

[18] H. Ruan and R. C. de Lamare, "Robust adaptive beamforming based on low-rank and cross-correlation techniques," IEEE Trans. Signal Process., vol. 64, no. 15, pp. 3919–3932, Aug. 2016.

[19] Z. Zhang, W. Liu, W. Leng, A. Wang, and H. Shi, "Interference-plus-noise covariance matrix reconstruction via spatial power spectrum sampling for robust adaptive beamforming," IEEE Signal Process. Lett., vol. 23, no. 1, pp. 121–125, Jan. 2016.

[20] B. Liao, C. Guo, L. Huang, Q. Li, and H. C. So, "Robust adaptive beamforming with precise main beam control," IEEE Trans. Aerosp. Electron. Syst., vol. 53, no. 1, pp. 345–356, Feb. 2017.

[21] K. H. Irani, Y. Huang, and S. A. Vorobyov, "SINR maximizing distributionally robust adaptive beamforming," IEEE Trans. Signal Process., vol. 73, pp. 2542–2557, 2025.

[22] L. You, K.-X. Li, J. Wang, X. Gao, X.-G. Xia, and B. Ottersten, "Massive MIMO transmission for LEO satellite communications," IEEE J. Sel. Areas Commun., vol. 38, no. 8, pp. 1851–1865, Aug. 2020.

[23] Y. Liu, Y. Wang, J. Wang, L. You, W. Wang, and X. Gao, "Robust downlink precoding for LEO satellite systems with per-antenna power constraints," IEEE Trans. Veh. Technol., vol. 71, no. 10, pp. 10694–10711, Oct. 2022.

[24] M. Alsenwi, E. Lagunas, and S. Chatzinotas, "Robust beamforming for massive MIMO LEO satellite communications: a risk-aware learning framework," IEEE Trans. Veh. Technol., vol. 73, no. 5, pp. 6560–6571, May 2024.

[25] A. Guidotti et al., "Architectures and key technical challenges for 5G systems incorporating satellites," IEEE Trans. Veh. Technol., vol. 68, no. 3, pp. 2624–2639, Mar. 2019.

[26] Z. Lin, M. Lin, T. de Cola, J.-B. Wang, W.-P. Zhu, and J. Cheng, "Supporting IoT with rate-splitting multiple access in satellite and aerial-integrated networks," IEEE Internet Things J., vol. 8, no. 14, pp. 11123–11134, Jul. 2021.

[27] Z. Lin, H. Niu, K. An, Y. Wang, G. Zheng, S. Chatzinotas, and Y. Hu, "Refracting RIS-aided hybrid satellite-terrestrial relay networks: joint beamforming design and optimization," IEEE Trans. Aerosp. Electron. Syst., vol. 58, no. 4, pp. 3717–3724, Aug. 2022.

[28] Y. He, Z. Lin, Z. Feng, et al., "LEO satellites meet movable antennas: an SEEI entropy driven agentic AI cross-domain optimization framework," Sci. China Inf. Sci., vol. 69, no. 10, Art. no. 200302, Oct. 2026.

[29] Y. He, Y. Xiao, S. Zhang, M. Jia, and Z. Li, "Direct-to-smartphone for 6G NTN: technical routes, challenges, and key technologies," IEEE Netw., vol. 38, no. 4, pp. 128–135, Jul. 2024.

[30] A. Elnashar, S. M. Elnoubi, and H. A. El-Mikati, "Further study on robust adaptive beamforming with optimum diagonal loading," IEEE Trans. Antennas Propag., vol. 54, no. 12, pp. 3647–3658, Dec. 2006.

[31] A. Elnashar, "Efficient implementation of robust adaptive beamforming based on worst-case performance optimisation," IET Signal Process., vol. 2, no. 4, pp. 381–393, 2008.

[32] A. Elnashar, "Dual-space trust-region active-set optimization for robust LCMV beamforming with multiple worst-case constraints," Research Square, preprint, doi: 10.21203/rs.3.rs-9807253/v1, 2026.

[33] 3GPP TR 38.821, Solutions for NR to support non-terrestrial networks (NTN), v16.2.0, 2023.

[34] 3GPP TS 38.108, NR; satellite access node radio transmission and reception, v18.1.0, 2024.

[35] 3GPP TR 38.811, Study on new radio (NR) to support non-terrestrial networks, v15.4.0, 2020.

[36] D. A. Vallado, P. Crawford, R. Hujsak, and T. S. Kelso, "Revisiting spacetrack report #3," AIAA/AAS Astrodynamics Specialist Conf., 2006.

[37] 3GPP TR 38.863, Non-terrestrial networks (NTN) related RF and co-existence aspects, v17.1.0, Sep. 2022.

[38] S. A. Vorobyov, A. B. Gershman, and Z.-Q. Luo, "Robust adaptive beamforming using worst-case performance optimization: a solution to the signal mismatch problem," IEEE Trans. Signal Process., vol. 51, no. 2, pp. 313–324, 2003.

[39] H. Steyskal, R. A. Shore, and R. L. Haupt, "Methods for null control and their effects on the radiation pattern," IEEE Trans. Antennas Propag., vol. 34, no. 3, pp. 404–409, Mar. 1986.

[40] M. H. Er, "Linear antenna array pattern synthesis with prescribed broad nulls," IEEE Trans. Antennas Propag., vol. 38, no. 9, pp. 1496–1498, Sep. 1990.

[41] R. Vescovo, "Consistency of constraints on nulls and on dynamic range ratio in pattern synthesis for antenna arrays," IEEE Trans. Antennas Propag., vol. 55, no. 10, pp. 2662–2670, Oct. 2007.

[42] Recommendation ITU-R S.1503-3, Functional description to be used in developing software tools for determining conformity of non-geostationary-satellite orbit fixed-satellite service systems with limits contained in Article 22 of the Radio Regulations, 2018.

[43] R. W. Berger et al., "The RAD750—a radiation hardened PowerPC processor for high performance spaceborne applications," in Proc. IEEE Aerospace Conf., vol. 5, 2001, pp. 2263–2272.

[44] Xilinx, "Radiation-tolerant Kintex UltraScale XQRKU060 FPGA," Data Sheet DS882, v1.3, Apr. 2022.

[45] B. Al Homssi et al., "Next generation mega satellite networks for access equality: opportunities, challenges, and performance," IEEE Commun. Mag., vol. 60, no. 4, pp. 18–24, Apr. 2022.

[46] S. Boyd and L. Vandenberghe, Convex Optimization. Cambridge: Cambridge University Press, 2004.

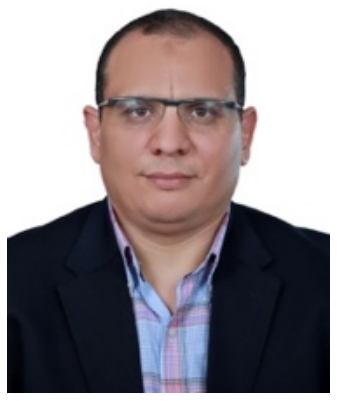

**AYMAN ELNASHAR** received his B.Sc., M.Sc., and Ph.D. degrees in Electrical Communications Engineering (1995, 1999, 2005) and holds an Executive MBA. He has 28 years of industry experience and more than a decade of academic engagement, spanning senior leadership roles, applied research, and teaching.

He is currently Vice President - Technology Strategy, Architecture & Innovation at e& UAE (etisalat) and Adjunct Professor at Khalifa University’s Department of Computer and Information Engineering., where he leads integrated strategies and innovation across mobile and fixed networks, IT, multi-cloud, and AI. He has spearheaded national and regional programs, including the region’s first 3G, 4G, and 5G launches. His work also includes large-scale telco and IT cloud modernization, AI-first transformation, sovereign AI cloud initiatives, API and platform monetization, and end-to-end automation. In parallel, he serves as an Advisory Board Member at Lablabee, driving innovation and strategic oversight in technology education.

Dr. Elnashar previously held senior leadership roles at du (UAE), Mobily (KSA), and Orange (Egypt), where he contributed to the design and rollout of large-scale mobile, fixed, and cloud infrastructures. He also plays a prominent role in the academic and innovation ecosystem as an Industry Advisory Board Member at NYU Abu Dhabi, RIT Dubai, and AUS.

He has authored three Wiley reference books and an extensive body of peer-reviewed publications and industry whitepapers, spanning applied 6G/5G/4G/IoT system design and theoretical advances in adaptive detection and beamforming, digital signal processing, and neural networks. His research interests span wireless networks (6G/5G/SatCom/WiFi), AI/ML, AI-native networks, cloud-native systems, smart cities, and IoT, with a focus on translating advanced theory into practical, real-world ICT solutions.